\PassOptionsToPackage{hyphens}{url}
\documentclass[journal=jctcce,manuscript=article]{achemso}
\usepackage[utf8]{inputenc}
\usepackage[T1]{fontenc}
\usepackage{ebgaramond}
\usepackage{amsmath,amssymb,amsfonts}
\usepackage{microtype}
\usepackage{graphicx}
\usepackage{booktabs}
\usepackage{hyperref}
\usepackage{orcidlink}
\hypersetup{colorlinks=true, allcolors=black}
\title{Quantum Boltzmann Equation for Static Correlation in Crystalline Solids}

\author{Romit Chakraborty\,\orcidlink{0000-0002-4638-6346}}
\affiliation{Point Reyes Sound, Inc., San Francisco, California, United States}
\email{romit@pointreyessound.com}

\begin{document}

\begin{abstract}
Mean-field approximations for crystalline solids are unstable at metallic and Dirac crossings and fail in strongly correlated regimes, whereas periodic wavefunction methods incur steep scaling. Here we generalize dissipative phase-space electronic kinetics to periodic Bloch space, introducing a stationary quantum Boltzmann transport framework closed autonomously by a non-idempotent cumulant kernel. Coupling damped Bloch relaxation with global Brillouin-zone chemical-potential equilibration and a supercell-invariant frontier scattering scale yields commensurate supercell invariance under matched integral regularization, smooth continuity to the molecular limit, and global electron conservation without material-specific smearing or Hubbard parameters. Across the hydrogen chain Mott and Peierls transitions, graphene, diamond and silicon equations of state, antiferromagnetic nickel oxide, and the neutral diamond vacancy, the framework suppresses zero-temperature occupation sloshing via smooth fractional regularization, preserves the single-reference limit in covalent crystals, maintains local magnetism, and stabilizes symmetric defect manifolds with compact memory usage.
\end{abstract}

\section{Introduction}
Predictive electronic structure modeling of crystalline solids remains divided between scalable mean-field approximations and costly correlated wavefunction methods. Semilocal Kohn--Sham density functional theory, such as PBE,\cite{perdew1996generalized} and periodic Hartree--Fock, denoted \texttt{KRHF} and \texttt{KUHF}, scale favorably across the Brillouin zone.\cite{kresse1996efficient,monkhorst1976special} Yet both fail across three well-known regimes. At gapless Dirac crossings in graphene, discontinuous zero-temperature step occupations trigger severe SCF oscillations that differ from long-wavelength metallic charge sloshing and typically force empirical electronic smearing.\cite{castro2009electronic,methfessel1989high,marzari1999thermal} Strongly correlated oxides such as antiferromagnetic $\mathrm{NiO}$ require material-specific Hubbard $+U$ or screened hybrid corrections to recover local moments and charge-transfer gaps.\cite{sawatzky1984magnitude,cheetham1983magnetic,anisimov1991band,dudarev1998electron,heyd2003hybrid} Degenerate open-shell defects, such as the unrelaxed $T_d$ neutral carbon vacancy $V_{\mathrm{C}}^0$ in diamond with an $a_1^2 t_2^2$ manifold, oscillate in un-smeared semilocal DFT or break spin symmetry in unrestricted single-reference treatments.\cite{davies1974gr1,gali2008ab,ma2020quantum}

Correlated periodic methods address these failures at much steeper computational cost. Low-order diagrammatic and embedding schemes such as dynamical mean-field theory scale as $\mathcal{O}(N_k^2 N_{\mathrm{AO}}^4)$,\cite{kotliar2006electronic,kunev2007nio} while Gaussian periodic coupled-cluster theory, \texttt{KCCSD}, scales as $\mathcal{O}(N_k^4 N_{\mathrm{AO}}^6)$ and diverges in stretched Mott regimes.\cite{mcclain2017gaussian,gruber2018applying} Stochastic and tensor-network benchmarks such as AFQMC and DMRG provide high accuracy but remain restricted to narrow geometries.\cite{motta2017towards,motta2020ground} This gap has motivated reduced-density-matrix functional theories, or RDMFT, and occupation-regularized frameworks that capture static correlation through fractional natural occupations at mean-field scaling.\cite{gibney2022density,gibney2023universal}

Here we extend our molecular Quantum Boltzmann Equation, \texttt{QBE-SCF}, and autonomous cumulant-kernel framework, \texttt{Q-BECK} and \texttt{Q-BESC}, to periodic Bloch space. We recast crystal electronic structure as a stationary Bhatnagar--Gross--Krook, or BGK, transport fixed-point equation\cite{bhatnagar1954model} coupled with global Brillouin-zone chemical-potential equilibration and a supercell-invariant cumulant closure. The resulting \texttt{k-QBE-SCF} and \texttt{k-Q-BECK} solvers deliver zero-temperature occupation regularization and static correlation modeling at mean-field scaling, while out-of-core range-separated Gaussian density fitting, \texttt{RSGDF}, keeps memory usage compact.\cite{sun2017gaussian,ye2021fast,sun2020recent}

\section{Theory}

\subsection{Bloch-Space Orthonormalization and Stationary BGK Transport}
Consider a periodic crystal with Bravais lattice vectors $\{\mathbf{a}_1, \mathbf{a}_2, \mathbf{a}_3\}$, $N_e$ valence electrons per unit cell, and a Brillouin-zone sampling mesh $\{\mathbf{k}, w_{\mathbf{k}}\}$ normalized so that $\sum_{\mathbf{k}} w_{\mathbf{k}} = 1$.\cite{monkhorst1976special} In a crystalline Gaussian atomic-orbital, or AO, basis $\{\phi_{\mu\mathbf{k}}(\mathbf{r})\}$, the Bloch overlap matrix $S_{\mu\nu}(\mathbf{k}) = \langle \phi_{\mu\mathbf{k}} | \phi_{\nu\mathbf{k}} \rangle$ is Hermitian and positive semi-definite. Because diffuse basis primitives in dense crystals can introduce near-linear dependencies, we diagonalize $S(\mathbf{k}) = U(\mathbf{k})\Lambda(\mathbf{k})U^\dagger(\mathbf{k})$ at each $\mathbf{k}$-point, discard eigenmodes with $\lambda < \eta$, and form thresholded L\"owdin transforms $X(\mathbf{k})$ and $X_{\mathrm{inv}}(\mathbf{k})$ satisfying
\begin{equation}
    X^\dagger(\mathbf{k}) S(\mathbf{k}) X(\mathbf{k}) = I_{n_{\mathrm{mo}}(\mathbf{k})}, \qquad
    X_{\mathrm{inv}}(\mathbf{k}) X(\mathbf{k}) = I_{n_{\mathrm{mo}}(\mathbf{k})},
    \label{eq:lowdin}
\end{equation}
where $X(\mathbf{k}) = U(\mathbf{k})\Lambda^{-1/2}(\mathbf{k})U^\dagger(\mathbf{k})$ when $S(\mathbf{k})$ is full-rank and $X(\mathbf{k}) = U_{\mathrm{keep}}(\mathbf{k})\Lambda_{\mathrm{keep}}^{-1/2}(\mathbf{k})$ when linear-dependence modes are removed. In this orthonormal Bloch representation, the crystal Fock operator transforms as $\tilde{\mathbf{F}}(\mathbf{k}) = X^\dagger(\mathbf{k}) \mathbf{F}(\mathbf{k}) X(\mathbf{k})$, and the spin-orbital one-particle reduced density matrix, or 1-RDM, transforms as ${}^{1}\tilde{\mathbf{P}}(\mathbf{k}) = s^{-1} X_{\mathrm{inv}}(\mathbf{k})\,{}^{1}\mathbf{P}(\mathbf{k})\,X_{\mathrm{inv}}^\dagger(\mathbf{k})$, with $s = 2$ for spin-restricted and $s = 1$ for spin-unrestricted calculations. This preserves the exact trace identity $\operatorname{Tr}[{}^{1}\mathbf{P}(\mathbf{k}) S(\mathbf{k})] = s\operatorname{Tr}[{}^{1}\tilde{\mathbf{P}}(\mathbf{k})]$, consistent with our molecular ${}^{1}\mathbf{P}$ formulation.

Following the BGK collision model of quantum phase-space transport\cite{bhatnagar1954model,chakraborty2026kqbe_patent} with a uniform momentum-independent relaxation rate $\tau^{-1}$, the stationary Bloch 1-RDM ${}^{1}\tilde{\mathbf{P}}(\mathbf{k})$ satisfies
\begin{equation}
    -i\bigl[\tilde{\mathbf{F}}_{\mathrm{eff}}(\mathbf{k}),\, {}^{1}\tilde{\mathbf{P}}(\mathbf{k})\bigr] = -\tau^{-1}\Bigl({}^{1}\tilde{\mathbf{P}}(\mathbf{k}) - {}^{1}\tilde{\mathbf{P}}_{\mathrm{eq}}(\mathbf{k}; \mu)\Bigr) + \tilde{\mathcal{I}}_{\mathrm{cum}}(\mathbf{k}),
    \label{eq:kbgk}
\end{equation}
where $\tilde{\mathbf{F}}_{\mathrm{eff}}(\mathbf{k})$ is the effective crystal Fock operator, ${}^{1}\tilde{\mathbf{P}}_{\mathrm{eq}}(\mathbf{k}; \mu)$ is the instantaneous local equilibrium attractor, and $\tilde{\mathcal{I}}_{\mathrm{cum}}(\mathbf{k})$ is a trace-free two-body cumulant scattering term satisfying $\sum_{\mathbf{k}} w_{\mathbf{k}} s \operatorname{Tr}[\tilde{\mathcal{I}}_{\mathrm{cum}}(\mathbf{k})] = 0$. Taking the Brillouin-zone trace of eq.~\ref{eq:kbgk} with uniform $\tau^{-1}$ gives the global conservation condition $\sum_{\mathbf{k}} w_{\mathbf{k}} s \operatorname{Tr}[{}^{1}\tilde{\mathbf{P}}(\mathbf{k})] = \sum_{\mathbf{k}} w_{\mathbf{k}} s \operatorname{Tr}[{}^{1}\tilde{\mathbf{P}}_{\mathrm{eq}}(\mathbf{k}; \mu)]$. At every iteration, we solve for a single global chemical potential $\mu$ across all crystal momenta simultaneously to enforce
\begin{equation}
    \left|\sum_{\mathbf{k}} w_{\mathbf{k}} \, s \operatorname{Tr}\bigl[{}^{1}\tilde{\mathbf{P}}_{\mathrm{eq}}(\mathbf{k}; \mu)\bigr] - N_e\right| < 10^{-12}.
    \label{eq:mu_cons}
\end{equation}
To reach the stationary point where $[\tilde{\mathbf{F}}_{\mathrm{eff}}(\mathbf{k}), {}^{1}\tilde{\mathbf{P}}(\mathbf{k})] = 0$ and ${}^{1}\tilde{\mathbf{P}}(\mathbf{k}) = {}^{1}\tilde{\mathbf{P}}_{\mathrm{eq}}(\mathbf{k}; \mu)$, we apply the damped convex update ${}^{1}\tilde{\mathbf{P}}^{(m+1)}(\mathbf{k}) = (1-\alpha)\,{}^{1}\tilde{\mathbf{P}}^{(m)}(\mathbf{k}) + \alpha\, {}^{1}\tilde{\mathbf{P}}_{\mathrm{eq}}^{(m)}(\mathbf{k}; \mu)$ with $\alpha \in (0, 1]$. Convergence is accelerated by Bloch commutator-DIIS\cite{pulay1980convergence} applied strictly to the Hermitian effective Fock operator using the residual $\mathbf{R}(\mathbf{k}) = [\tilde{\mathbf{F}}_{\mathrm{eff}}(\mathbf{k}),\, {}^{1}\tilde{\mathbf{P}}(\mathbf{k})]$. Because ${}^{1}\tilde{\mathbf{P}}_{\mathrm{eq}}^{(m)}(\mathbf{k}; \mu)$ is Hermitian with eigenvalues in $[0, 1]$ and trace $N_e$, every iterate preserves Hermiticity, ensemble 1-RDM $N$-representability $0 \preceq {}^{1}\tilde{\mathbf{P}}^{(m+1)}(\mathbf{k}) \preceq \mathbf{I}$, and global electron count throughout the SCF cycle. In the mean-field limit $\tilde{\mathcal{I}}_{\mathrm{cum}} = 0$, termed \texttt{k-QBE-SCF}, symmetry-preserving averaging across degenerate Fermi-level manifolds mitigates zero-temperature occupation oscillations without empirical thermal smearing.

\subsection{Supercell-Invariant Cumulant-Kernel Closure}
Deviation of a correlated Bloch 1-RDM ${}^{1}\tilde{\mathbf{P}}(\mathbf{k})$ from single-determinant idempotency is measured by the positive semi-definite non-idempotency operator
\begin{equation}
    \tilde{\Delta}_2(\mathbf{k}) = {}^{1}\tilde{\mathbf{P}}(\mathbf{k}) - \bigl({}^{1}\tilde{\mathbf{P}}(\mathbf{k})\bigr)^2, \qquad
    \operatorname{Tr}_{\mathrm{BZ}}[\tilde{\Delta}_2] = \sum_{\mathbf{k}} w_{\mathbf{k}} \, s \operatorname{Tr}\bigl[\tilde{\Delta}_2(\mathbf{k})\bigr] = \sum_{\mathbf{k}} w_{\mathbf{k}} \sum_n s\, n_{n\mathbf{k}}(1 - n_{n\mathbf{k}}).
    \label{eq:delta2}
\end{equation}
This trace vanishes identically for any idempotent band insulator where $n_{n\mathbf{k}} \in \{0, 1\}$, and reaches its maximum on half-occupied frontier bands where $n_{n\mathbf{k}} = 1/2$.

To close eq.~\ref{eq:kbgk} autonomously without material-specific fitting while maintaining invariance under commensurate supercell folding, we construct a smooth Fermi susceptibility envelope centered at the reference chemical potential $\mu_0$:
\begin{equation}
    w_{n\mathbf{k}} = \operatorname{sech}^2\!\left(\frac{\varepsilon_{n\mathbf{k}} - \mu_0}{\Delta_0}\right), \qquad
    \mathbf{W}(\mathbf{k}) = \sum_n w_{n\mathbf{k}} \, |\psi_{n\mathbf{k}}\rangle\langle\psi_{n\mathbf{k}}|,
    \label{eq:suscept}
\end{equation}
where $\Delta_0 \sim \mathcal{O}(0.5\,E_{\mathrm{h}})$ is a universal atomic-unit valence energy scale transferred fixed from molecular \texttt{Q-BECK} without per-material tuning. In pure-Coulomb Kohn--Sham references such as symmetry-adapted graphene, evaluating the Hartree potential of $\mathbf{W}(\mathbf{k})$ directly introduces a spurious $\mathbf{G}=\mathbf{0}$ background shift because $\operatorname{Tr}_{\mathrm{BZ}}[\mathbf{W} S] = W_{\mathrm{BZ}} \neq N_e$. We remove this $\mathbf{G}=\mathbf{0}$ divergence identically by defining the strictly trace-neutral susceptibility fluctuation density
\begin{equation}
    \delta \mathbf{W}(\mathbf{k}) = \mathbf{W}(\mathbf{k}) - \frac{W_{\mathrm{BZ}}}{N_e}\, {}^{1}\mathbf{P}_{\mathrm{ref}}(\mathbf{k}), \qquad
    \sum_{\mathbf{k}} w_{\mathbf{k}} \operatorname{Tr}\bigl[\delta \mathbf{W}(\mathbf{k}) S(\mathbf{k})\bigr] = 0.
    \label{eq:neutral_pw}
\end{equation}

Using a single density-fitted Coulomb--exchange contraction $\mathcal{G}[\mathbf{W}](\mathbf{k}) = 2J[\mathbf{W}](\mathbf{k}) - K[\mathbf{W}](\mathbf{k})$, or $J[\delta \mathbf{W}](\mathbf{k})$ for pure-Coulomb DFT-BGK references, we evaluate the intensive Brillouin-zone frontier scattering scale
\begin{equation}
    \omega_{\mathrm{act}} = \mathcal{N}\!\left(\frac{W_{\mathrm{BZ}}}{N_e}\right)
    \frac{\sum_{\mathbf{k}} w_{\mathbf{k}} \sum_n w_{n\mathbf{k}} \, \langle \psi_{n\mathbf{k}} | \mathcal{G}[\mathbf{W}](\mathbf{k}) | \psi_{n\mathbf{k}} \rangle}{\sum_{\mathbf{k}} w_{\mathbf{k}} \sum_n w_{n\mathbf{k}}},
    \label{eq:omega_act}
\end{equation}
where $\mathcal{N}(W_{\mathrm{BZ}}/N_e)$ is a dimensionless intensive normalization depending solely on the ratio of frontier susceptibility weight to electron count. Under a commensurate $M$-fold supercell replication mapping $N_k = M$ onto a $\Gamma$-only supercell of volume $M\Omega$ with matched Brillouin-zone weights, Ewald singularity treatment, overlap threshold $\eta$, and global chemical-potential bisection, the real-space susceptibility density $\mathbf{W}(\mathbf{r}, \mathbf{r}')$ and operator $\mathcal{G}[\mathbf{W}]$ remain invariant while both $W_{\mathrm{BZ}}$ and $N_e$ scale linearly with $M$. Consequently, $\omega_{\mathrm{act}}$ is an exact commensurate supercell invariant.

The effective crystal Fock operator is dressed linearly by the non-idempotency gradient $\partial \tilde{\Delta}_2 / \partial ({}^{1}\tilde{\mathbf{P}}) = \mathbf{I} - 2\,{}^{1}\tilde{\mathbf{P}}(\mathbf{k})$ and equilibrated against a smooth $C^\infty$ hyperbolic-tangent attractor:
\begin{align}
    \tilde{\mathbf{F}}_{\mathrm{eff}}(\mathbf{k}) &= \tilde{\mathbf{F}}(\mathbf{k}) - c_{\mathrm{dress}} \omega_{\mathrm{eff}}\Bigl(\mathbf{I} - 2\,{}^{1}\tilde{\mathbf{P}}(\mathbf{k})\Bigr), \label{eq:fock_dress} \\
    n_{n\mathbf{k}}^{\mathrm{eq}}(\mu) &= \frac{1}{2}\left[1 - \tanh\!\left(\frac{\varepsilon_{n\mathbf{k}} - \mu}{2\omega_{\mathrm{eff}}}\right)\right] = \frac{1}{1 + \exp\!\bigl[(\varepsilon_{n\mathbf{k}} - \mu)/\omega_{\mathrm{eff}}\bigr]}, \label{eq:occ_tanh}
\end{align}
where $\omega_{\mathrm{eff}} \propto \omega_{\mathrm{act}}$, universal dimensionless coefficients $c_{\mathrm{dress}}$ and $c_{\mathrm{corr}}$ are transferred fixed from molecular \texttt{Q-BECK}, and $\mu$ is solved globally via eq.~\ref{eq:mu_cons}. Although eq.~\ref{eq:occ_tanh} is algebraically equivalent to a Fermi--Dirac profile of width $\omega_{\mathrm{eff}}$, \texttt{k-Q-BECK} differs from thermal smearing in three ways. First, $\omega_{\mathrm{eff}}$ is set autonomously by the crystal Coulomb--exchange susceptibility rather than an empirical electronic temperature. Second, the effective Fock operator includes the self-consistent non-idempotency dressing potential $-c_{\mathrm{dress}}\omega_{\mathrm{eff}}(\mathbf{I} - 2{}^{1}\tilde{\mathbf{P}})$. Third, the total crystal energy per unit cell is evaluated as a non-variational stationary closure without an entropic $-TS$ free-energy term:
\begin{equation}
    E_{\mathrm{tot}} = E_{\mathrm{mf}}\bigl[{}^{1}\tilde{\mathbf{P}}_{\mathrm{ref}}\bigr] + E_{\mathrm{corr}}, \qquad
    E_{\mathrm{corr}} = -c_{\mathrm{corr}}\,\omega_{\mathrm{act}}\,\operatorname{Tr}_{\mathrm{BZ}}[\tilde{\Delta}_2].
    \label{eq:etot_qbeck}
\end{equation}
Because $\omega_{\mathrm{act}}$ is evaluated from the reference state rather than differentiated functionally with respect to ${}^{1}\tilde{\mathbf{P}}(\mathbf{k})$, eqs.~\ref{eq:fock_dress}--\ref{eq:etot_qbeck} form a non-variational stationary closure. In wide-gap insulators where the band gap greatly exceeds $\Delta_0$, the susceptibility weights $w_{n\mathbf{k}}$ decay exponentially across the gap. This drives $\omega_{\mathrm{act}} \to 0$, saturates the hyperbolic tangent to $\pm 1$, and recovers exact single-reference idempotency with $\operatorname{Tr}_{\mathrm{BZ}}[\tilde{\Delta}_2] < 10^{-14}$ autonomously. Conversely, in gapless semimetals, stretched Mott chains, and degenerate defects, finite frontier susceptibility activates $\omega_{\mathrm{eff}} > 0$ and smooths the occupation manifold. When explicit active-band two-body cumulants are available for a chosen crystal subspace, such as from $\Gamma$-point supercell \texttt{CASSCF}/\texttt{CASCI} or momentum-conserving Wannier active spaces streamed from \texttt{RSGDF}, they can be embedded directly into $\tilde{\mathcal{I}}_{\mathrm{cum}}(\mathbf{k})$ within \texttt{k-Q-BESC}.

\section{Computational Details}
All periodic calculations were built on \texttt{PySCF}\cite{sun2020recent} using Goedecker--Teter--Hutter norm-conserving pseudopotentials, \texttt{gth-pade},\cite{goedecker1996separable} and short-range molecularly optimized Gaussian basis sets, \texttt{gth-dzvp-molopt-sr} and \texttt{gth-tzvp}.\cite{vandeVondele2007gaussian} Three-center electron repulsion integrals $L_{\mu\nu}^P(\mathbf{k}, \mathbf{q})$ were generated with \texttt{RSGDF}\cite{ye2021fast} streamed out-of-core via disk-backed HDF5 storage, using Ewald integrable-singularity regularization, \texttt{exxdiv='ewald'}, for $\mathbf{q} \to \mathbf{0}$ exchange and cumulant contractions.\cite{sun2017gaussian} While Bloch density-matrix diagonalization, $\mu$-bisection, and cumulant-kernel updates scale cubically as $\mathcal{O}(N_k N_{\mathrm{AO}}^3)$, full periodic Hartree--Fock and \texttt{RSGDF} calculations retain the standard $\mathcal{O}(N_k^2)$ $\mathbf{k}$-pair cost of three-center integral generation and exact-exchange contractions. Because the cumulant closure needs only $\mathcal{O}(N_k N_{\mathrm{AO}}^2)$ density-matrix working storage alongside out-of-core integral streaming, peak resident memory stays below $5.72\,\mathrm{GB}$ across the entire benchmark set, enabling double-precision CPU execution on standard single-node workstation hardware without specialized high-memory clusters.

Before production benchmarks, we verified two consistency limits, detailed in Supporting Information Section S1. First, a 2-atom $\mathrm{H}_2$ chain at $R = 1.8\,a_0$ on a $1\times1\times4$ $\mathbf{k}$-mesh matches the per-unit-cell energy of an 8-atom $\Gamma$-point $\mathrm{H}_8$ supercell to $3.62\times 10^{-10}\,E_{\mathrm{h}}$ for \texttt{k-QBE-SCF} and $5.76\times 10^{-10}\,E_{\mathrm{h}}$ for \texttt{k-Q-BECK}. Second, isolated $\mathrm{H}_2$ and $\mathrm{H}_4$ molecules in a $20\,\text{\AA}$ cubic box at $\Gamma$ reproduce molecular \texttt{Q-BECK} energies to $7.77\times 10^{-7}\,E_{\mathrm{h}}$ and $7.89\times 10^{-7}\,E_{\mathrm{h}}$, respectively, with global electron trace conservation of $3.11\times 10^{-14}$.

\section{Results and Discussion}

\subsection{1-D H Chain}
\begin{figure}[htbp]
    \centering
    \includegraphics[width=\textwidth]{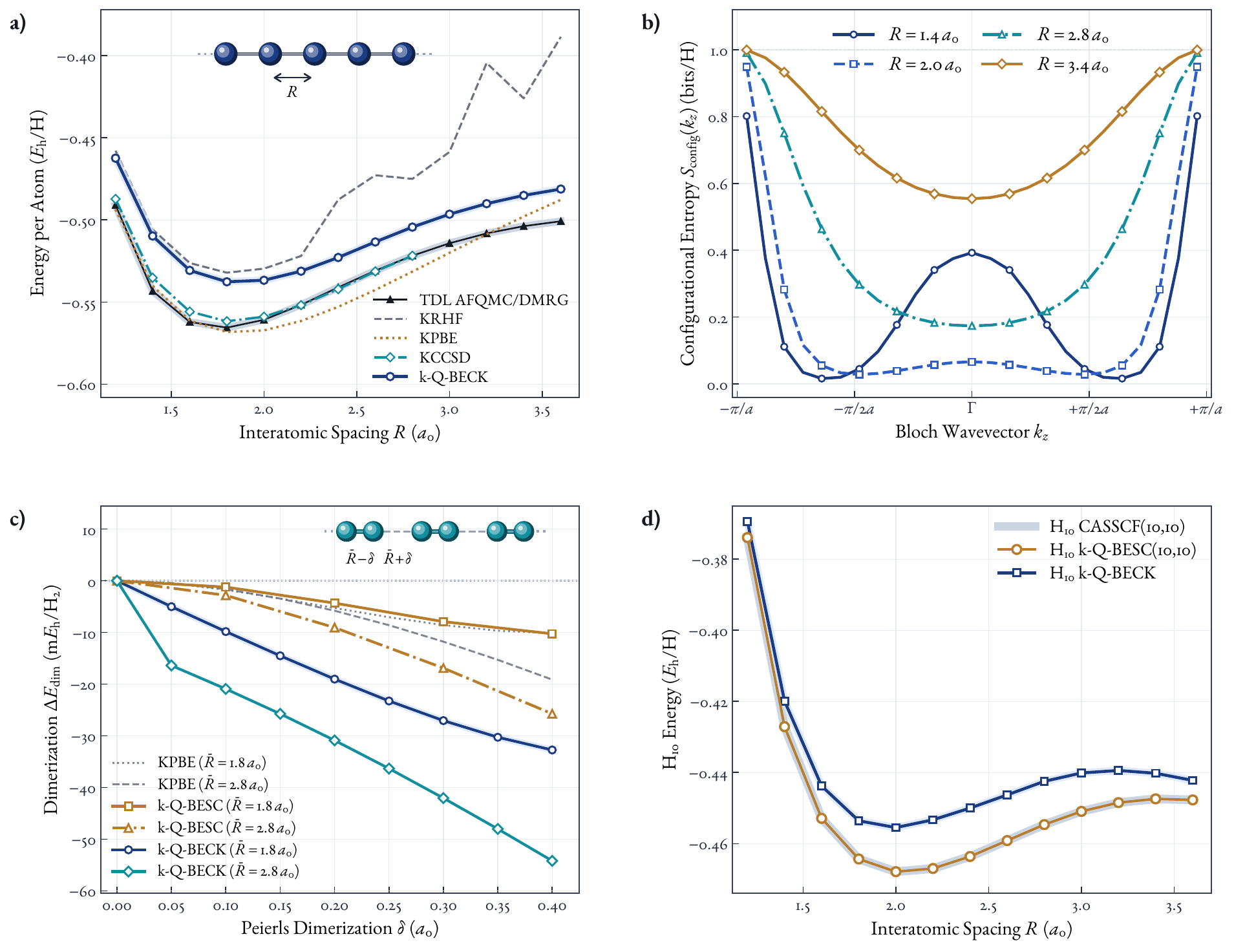}
    \caption{1D periodic hydrogen chain in \texttt{gth-dzvp-molopt-sr}/\texttt{gth-pade}. a) Symmetric stretch on a $1\times1\times25$ mesh comparing AFM \texttt{KUHF}-seeded \texttt{k-Q-BECK} against \texttt{KRHF}, \texttt{KPBE}, \texttt{KCCSD} on $1\times1\times7$ diverging for $R \ge 3.0\,a_0$, and TDL AFQMC/DMRG.\cite{motta2017towards} b) Topological configurational entropy $S_{\mathrm{config}}(k_z)$ in bits/H tracking Mott localization toward $1\,\mathrm{bit/H}$. c) Peierls dimerization $\Delta E_{\mathrm{dim}}(\delta)$ comparing \texttt{k-Q-BECK} and \texttt{KPBE} on $1\times1\times25$ with $\Gamma$-point $\mathrm{H}_{10}$ \texttt{k-Q-BESC}(10,10) at $\bar{R} = 1.8$ and $2.8\,a_0$. d) $\Gamma$-point $\mathrm{H}_{10}$ \texttt{CASSCF}(10,10), \texttt{k-Q-BESC}(10,10), and \texttt{k-Q-BECK} energy parity.}
    \label{fig:hchain}
\end{figure}

The 1D periodic hydrogen chain is the canonical benchmark for strong static correlation in extended solids.\cite{motta2017towards,motta2020ground} Figure~\ref{fig:hchain} and Table~\ref{tab:hchain} show symmetric stretch curves across $R \in [1.2, 3.6]\,a_0$ for a 2-atom unit cell on a $1\times1\times25$ $\mathbf{k}$-mesh in \texttt{gth-dzvp-molopt-sr}. We also report $\Gamma$-point $\mathrm{H}_{10}$ parity against warm-started orbital-optimized \texttt{CASSCF}(10,10) in the same basis and Hamiltonian, together with Peierls dimerization sweeps over $\delta \in [0.00, 0.40]\,a_0$ at mean spacings $\bar{R} = 1.8$ and $2.8\,a_0$.

\begin{table}[htbp]
\centering
\caption{1D Periodic Hydrogen Chain Energies per Atom ($E_{\mathrm{h}}/\mathrm{H}$), Non-Idempotency Trace ($\operatorname{Tr}[\tilde{\Delta}_2]/\mathrm{H}$), and Topological Configurational Entropy ($S_{\mathrm{config}}/\mathrm{H}$, bits) Across the Metal-to-Mott Stretch ($1\times1\times25$ $\mathbf{k}$-mesh, \texttt{gth-dzvp-molopt-sr}/\texttt{gth-pade}). $\mathrm{H}_{10}$ $\Gamma$-point \texttt{CASSCF}(10,10) parity is listed alongside thermodynamic-limit (TDL) AFQMC/DMRG references.}
\label{tab:hchain}
\scriptsize
\setlength{\tabcolsep}{4.4pt}
\begin{tabular}{ccccccccccc}
\toprule
 & \multicolumn{7}{c}{1D Periodic Chain ($1\times1\times25$)} & \multicolumn{3}{c}{$\Gamma$-Point $\mathrm{H}_{10}$} \\
\cmidrule(lr){2-8} \cmidrule(lr){9-11}
$R$ ($a_0$) & KRHF & KPBE & KCCSD\textsuperscript{a} & \texttt{k-Q-BECK} & $\operatorname{Tr}[\tilde{\Delta}_2]/\mathrm{H}$ & $S_{\mathrm{config}}/\mathrm{H}$ & TDL Ref.\textsuperscript{b} & CASSCF & \texttt{k-Q-BESC} & \texttt{k-Q-BECK} \\
\midrule
1.4 & $-0.5058$ & $-0.5401$ & $-0.5352$ & $-0.5098$ & 0.0838 & 0.229 & $-0.5433$ & $-0.4271$ & $-0.4271$ & $-0.4199$ \\
1.8 & $-0.5321$ & $-0.5683$ & $-0.5617$ & $-0.5377$ & 0.0720 & 0.188 & $-0.5656$ & $-0.4643$ & $-0.4643$ & $-0.4536$ \\
2.2 & $-0.5220$ & $-0.5616$ & $-0.5519$ & $-0.5312$ & 0.0790 & 0.197 & $-0.5517$ & $-0.4670$ & $-0.4670$ & $-0.4533$ \\
2.6 & $-0.4728$ & $-0.5426$ & $-0.5314$ & $-0.5134$ & 0.0464 & 0.335 & $-0.5309$ & $-0.4591$ & $-0.4591$ & $-0.4463$ \\
3.0 & $-0.4586$ & $-0.5200$ & div.\textsuperscript{a} & $-0.4965$ & 0.0187 & 0.547 & $-0.5142$ & $-0.4509$ & $-0.4509$ & $-0.4401$ \\
3.6 & $-0.3885$ & $-0.4878$ & div.\textsuperscript{a} & $-0.4812$ & 0.0046 & 0.819 & $-0.5008$ & $-0.4477$ & $-0.4477$ & $-0.4422$ \\
\bottomrule
\end{tabular}
\vspace{2pt}
\par\noindent\scriptsize\textsuperscript{a}KCCSD evaluated on a $1\times1\times7$ mesh; ``div.'' denotes single-reference CC non-convergence for $R \ge 3.0\,a_0$. \textsuperscript{b}TDL AFQMC/DMRG reference energies from Motta \textit{et al.} (2017). \texttt{k-Q-BECK} initialized from AFM broken-symmetry \texttt{KUHF}; $S_{\mathrm{config}}/\mathrm{H}$ denotes spin-traced spatial 1-RDM binary entropy in bits/H.
\end{table}

Periodic coupled cluster, \texttt{KCCSD}, evaluated on a $1\times1\times7$ mesh diverges for $R \ge 3.0\,a_0$ as the Mott insulating regime develops, while spin-restricted \texttt{KRHF} climbs far above the dissociation limit. In contrast, AFM \texttt{KUHF}-seeded \texttt{k-Q-BECK} converges smoothly across all 13 bond lengths on the full $1\times1\times25$ mesh, as shown in Figure~\ref{fig:hchain}a and Table~\ref{tab:hchain}. It locates equilibrium at $R = 1.8\,a_0$ with $-0.5377\,E_{\mathrm{h}}/\mathrm{H}$ and tracks parallel to the TDL AFQMC/DMRG asymptote through dissociation, reaching $-0.4812\,E_{\mathrm{h}}/\mathrm{H}$ at $R = 3.6\,a_0$.

To diagnose the metal-to-Mott transition directly in Bloch space, we compute the momentum-resolved topological configurational entropy $S_{\mathrm{config}}(\mathbf{k}) = -\sum_m [n_m^{\mathrm{sp}}(\mathbf{k})\log_2 n_m^{\mathrm{sp}}(\mathbf{k}) + (1-n_m^{\mathrm{sp}}(\mathbf{k}))\log_2(1-n_m^{\mathrm{sp}}(\mathbf{k}))]$ in bits/H from the spin-traced spatial 1-RDM $\bar{\mathbf{P}}(\mathbf{k}) = \frac{1}{2}({}^{1}\tilde{\mathbf{P}}_\alpha(\mathbf{k}) + {}^{1}\tilde{\mathbf{P}}_\beta(\mathbf{k}))$. This generalizes our molecular \texttt{QBE-SCF} spatial-entanglement diagnostic to crystalline bands, shown in Figure~\ref{fig:hchain}b. In the compressed metallic regime from $R = 1.4$ to $2.0\,a_0$, $S_{\mathrm{config}}(k_z)$ vanishes across the Brillouin-zone interior and peaks strictly at the zone-boundary Fermi crossings $k_z = \pm\pi/a$, with a Brillouin-zone average of $0.188$ to $0.229\,\mathrm{bits/H}$. As the chain stretches from $R = 2.8$ to $3.6\,a_0$, $S_{\mathrm{config}}(k_z)$ floods uniformly across the entire Brillouin zone and rises to $0.819\,\mathrm{bits/H}$ at $R = 3.6\,a_0$, approaching the exact $1.0\,\mathrm{bit/H}$ localized spin-$1/2$ limit.

On the $\Gamma$-point $\mathrm{H}_{10}$ chain with matched Hamiltonians, AFM \texttt{KUHF}-seeded \texttt{k-Q-BECK} follows warm-started orbital-optimized \texttt{CASSCF}(10,10) smoothly across the full dissociation curve, remaining within $4.6$ to $13.7\,\mathrm{m}E_{\mathrm{h}}/\mathrm{H}$ through the recoupling region and narrowing to $+5.5\,\mathrm{m}E_{\mathrm{h}}/\mathrm{H}$ at $R=3.6\,a_0$, as listed in Table~\ref{tab:hchain}. Embedding the active-band two-body cumulant via \texttt{k-Q-BESC}(10,10) removes this residual offset completely. It recovers \texttt{CASSCF}(10,10) to within $7.2\times 10^{-10}\,E_{\mathrm{h}}$ across all 13 bond lengths at $817.3\,\mathrm{MB}$ peak RSS in Figure~\ref{fig:hchain}d, while tracking the monotonic rise of exact $\operatorname{Tr}[\tilde{\Delta}_2]/\mathrm{H}$ from $0.014$ at $R=1.2\,a_0$ to $0.376$ at $R=3.6\,a_0$ in Table~\ref{tab:hchain}. This comparison cleanly separates the autonomous one-particle closure \texttt{k-Q-BECK} from explicit two-particle active-band embedding in \texttt{k-Q-BESC}. Under alternating Peierls distortion $\delta$, \texttt{k-Q-BECK} stabilizes the dimerized phase smoothly, giving $\Delta E_{\mathrm{dim}} = -32.74\,\mathrm{m}E_{\mathrm{h}}/\mathrm{H}_2$ at $\bar{R}=1.8\,a_0$ and $-54.19\,\mathrm{m}E_{\mathrm{h}}/\mathrm{H}_2$ at $\bar{R}=2.8\,a_0$ for $\delta=0.40\,a_0$, while opening the orbital gap monotonically. Embedding explicit multi-bond correlation via $\Gamma$-point $\mathrm{H}_{10}$ \texttt{k-Q-BESC}(10,10) matches \texttt{CASSCF}(10,10) within $6.9\times 10^{-10}\,E_{\mathrm{h}}$ at $705.2\,\mathrm{MB}$ peak RSS and restores the exact quadratic onset at small $\delta$, yielding $-10.26\,\mathrm{m}E_{\mathrm{h}}/\mathrm{H}_2$ at $\bar{R}=1.8\,a_0$, close to \texttt{KPBE} at $-10.14\,\mathrm{m}E_{\mathrm{h}}/\mathrm{H}_2$, and $-25.74\,\mathrm{m}E_{\mathrm{h}}/\mathrm{H}_2$ at $\bar{R}=2.8\,a_0$, exceeding \texttt{KPBE} at $-19.12\,\mathrm{m}E_{\mathrm{h}}/\mathrm{H}_2$ in Figure~\ref{fig:hchain}c.

\subsection{Graphene}
\begin{figure}[htbp]
    \centering
    \includegraphics[width=\textwidth]{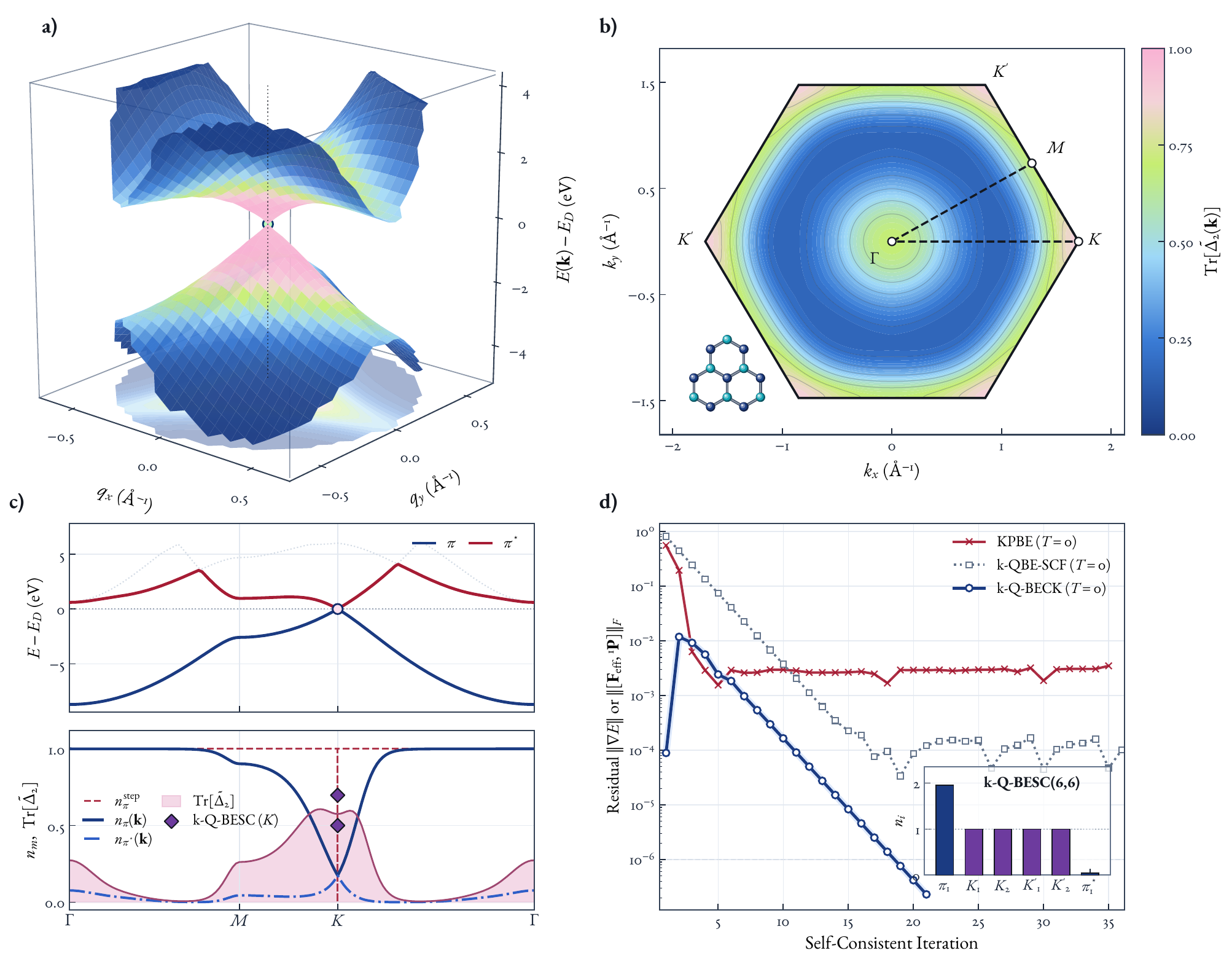}
    \caption{Graphene at $T_{\mathrm{smear}} = 0\,\mathrm{K}$ in \texttt{gth-dzvp-molopt-sr}/\texttt{gth-pade}. a) \texttt{k-Q-BECK} $\pi/\pi^*$ Dirac cone at $K$ colored by $\operatorname{Tr}[\tilde{\Delta}_2(\mathbf{k})]$. b) Full Brillouin-zone $\operatorname{Tr}[\tilde{\Delta}_2(\mathbf{k})]$ atlas unfolded from $36\times36\times1$ with $N_k^{\mathrm{IBZ}}=127$. c) $\Gamma\!\to\!M\!\to\!K\!\to\!\Gamma$ dispersion on top, and $T=0$ step versus smooth \texttt{k-Q-BECK} occupations, $\operatorname{Tr}[\tilde{\Delta}_2]$, and folded $\sqrt{3}\times\sqrt{3}$ \texttt{k-Q-BESC}(6,6) benchmarks at $K$ as purple diamonds on bottom. d) $36\times36\times1$ SCF convergence trajectories with inset showing the singlet \texttt{k-Q-BESC}(6,6) $\pi/\pi^*$ natural-occupation plateau.}
    \label{fig:graphene}
\end{figure}

Graphene at $a = 2.46\,\text{\AA}$ with $15\,\text{\AA}$ vacuum presents a stringent SCF convergence test whenever $\Gamma$-centered Brillouin-zone meshes sample the gapless $K/K'$ Dirac points at $T_{\mathrm{smear}} = 0\,\mathrm{K}$.\cite{castro2009electronic} Figure~\ref{fig:graphene} and Table~\ref{tab:graphene} compare un-smeared \texttt{KPBE} against \texttt{k-Q-BECK} using the trace-neutral fluctuation eq.~\ref{eq:neutral_pw} across five Dirac-hitting meshes from $6\times6\times1$ up to space-group and time-reversal symmetry-reduced $36\times36\times1$ with $N_k^{\mathrm{IBZ}} = 127$.

\begin{table}[htbp]
\centering
\caption{2D Graphene (\texttt{gth-dzvp-molopt-sr}/\texttt{gth-pade}): (a) Zero-temperature ($T_{\mathrm{smear}} = 0\,\mathrm{K}$) SCF convergence across Dirac-hitting $\Gamma$-centered IBZ meshes (2-atom cell), where un-smeared \texttt{KPBE} sloshes on all five meshes while \texttt{k-Q-BECK} converges smoothly; and (b) spin-pure singlet \texttt{k-Q-BESC}(6e,6o) active-band embedding in the $K/K'$-folded $\sqrt{3}\times\sqrt{3}\,R30^\circ$ supercell (6 C atoms, 78 AOs, $\Gamma$-point).}
\label{tab:graphene}
\scriptsize
\setlength{\tabcolsep}{4.0pt}
\textbf{(a) 2-Atom Primitive Cell Mesh Sweep ($T_{\mathrm{smear}} = 0\,\mathrm{K}$, Symmetry-Reduced IBZ)}\\[2pt]
\begin{tabular}{ccccccccc}
\toprule
Mesh & $N_k^{\mathrm{IBZ}}$ & KPBE Conv. & KPBE $\|\nabla E\|$ & \texttt{k-Q-BECK} Conv. & $E_{\mathrm{tot}}$ ($E_{\mathrm{h}}$) & $\operatorname{Tr}[\tilde{\Delta}_2]$ & RSS (MB) & Wall (s) \\
\midrule
$6\times6\times1$ & 7 & No & $4.61\times10^{-2}$ & Yes & $-11.430986$ & 0.3860 & 606.9 & 39.0 \\
$12\times12\times1$ & 19 & No & $1.02\times10^{-2}$ & Yes & $-11.433133$ & 0.3891 & 1362.8 & 132.4 \\
$18\times18\times1$ & 37 & No & $6.66\times10^{-3}$ & Yes & $-11.433364$ & 0.3888 & 2894.3 & 306.4 \\
$24\times24\times1$ & 61 & No & $4.61\times10^{-3}$ & Yes & $-11.433428$ & 0.3887 & 4830.1 & 549.8 \\
$36\times36\times1$ & 127 & No & $3.49\times10^{-3}$ & Yes & $-11.433472$ & 0.3886 & 5718.0 & 1379.8 \\
\bottomrule
\end{tabular}

\vspace{6pt}
\textbf{(b) Folded $\sqrt{3}\times\sqrt{3}\,R30^\circ$ Dirac $\pi/\pi^*$ Embedding (6 C Atoms, $\Gamma$-Point, Per 2-Atom Cell)}\\[2pt]
\setlength{\tabcolsep}{3.4pt}
\begin{tabular}{lcccccc}
\toprule
Method & $E_{\mathrm{tot}}/2\mathrm{C}$ ($E_{\mathrm{h}}$) & $\Delta E_{\mathrm{CAS}}/2\mathrm{C}$ ($\mathrm{m}E_{\mathrm{h}}$) & $\operatorname{Tr}[\tilde{\Delta}_2]/2\mathrm{C}$ & $\langle S^2 \rangle$ & Active $2p_z$ Natural Occupations $n_i$ & RSS (MB) \\
\midrule
\texttt{RHF} & $-10.995152$ & $0.00$ & 0.0000 & 0.0000 & $\{2.00,\, 2.00,\, 2.00,\, 0.00,\, 0.00,\, 0.00\}$ & 661.6 \\
\texttt{k-Q-BESC}(6e,6o) & $-11.086747$ & $-91.60$ & 0.6975 & 0.0000 & $\{1.95,\, 1.00,\, 1.00,\, 1.00,\, 1.00,\, 0.05\}$ & 661.6 \\
\bottomrule
\end{tabular}
\end{table}

As shown in Figure~\ref{fig:graphene}a--c, the bare Kohn--Sham operator at the converged \texttt{k-Q-BECK} density preserves the linear massless Dirac cone with $\Delta E_K = 0.04\,\mathrm{meV}$ and $v_F = 0.97\times 10^6\,\mathrm{m/s}$. At the same time, the smooth $C^\infty$ hyperbolic-tangent attractor with $\omega_{\mathrm{eff}} = 1.23\,\mathrm{eV}$ regularizes the singular zero-temperature Fermi step at $K$ without empirical thermal smearing. Non-idempotency therefore concentrates into six $C_6$-symmetric halos pinned to the $K/K'$ vertices with $\max \operatorname{Tr}[\tilde{\Delta}_2(\mathbf{k})] = 0.865$, leaving deep $\sigma$ and $\pi$ bands strictly idempotent. These halos represent autonomous occupation regularization of the vanishing Dirac gap rather than an independent many-body quasiparticle renormalization.

Un-smeared \texttt{KPBE} fails to converge on all five meshes due to persistent Dirac-point occupation oscillations, stalling at final orbital gradients between $3.49\times 10^{-3}$ and $4.61\times 10^{-2}$ in Figure~\ref{fig:graphene}d. By contrast, \texttt{k-Q-BECK} converges monotonically on every mesh, finishing in 21 iterations at $36\times36\times1$. The total energy converges smoothly from $-11.430986\,E_{\mathrm{h}}$ at $6\times6\times1$ to $-11.433472\,E_{\mathrm{h}}$ at $36\times36\times1$ with a stable Brillouin-zone cumulant trace $\operatorname{Tr}_{\mathrm{BZ}}[\tilde{\Delta}_2] = 0.3886$ and peak RSS below $5.72\,\mathrm{GB}$. A controlled seven-method ablation on the $12\times12\times1$ mesh in Supporting Information Section S4 confirms that damped and level-shifted $T=0$ \texttt{KPBE} still fails to converge, whereas matched-width Fermi--Dirac smearing at $\sigma = \omega_{\mathrm{eff}} = 0.0451\,E_{\mathrm{h}}$ shifts the total energy upward by $+36.5\,\mathrm{m}E_{\mathrm{h}}$. By contrast, \texttt{k-Q-BECK} avoids thermal energy distortion, shows a $+7.0\%$ non-idempotency increase from self-consistent Fock dressing with $\operatorname{Tr}_{\mathrm{BZ}}[\tilde{\Delta}_2] = 0.3891$ versus $0.3637$ undressed, and maintains ensemble 1-RDM $N$-representability at every iteration with eigenvalues in $[-2.9\times 10^{-16}, 1.000000]$ and trace error $\le 8.9\times 10^{-15}$.

To benchmark explicit many-body $\pi$-electron static correlation at the Dirac crossing, we fold both $K$ and $K'$ onto $\Gamma$ in a 6-atom $\sqrt{3}\times\sqrt{3}\,R30^\circ$ supercell containing 78 AOs and the complete $2p_z$ $\pi/\pi^*$ manifold. Spin-pure singlet \texttt{k-Q-BESC}(6e,6o) converges with $\langle S^2 \rangle = 0.0000$ at $661.6\,\mathrm{MB}$ peak RSS. Active-band two-body cumulant embedding yields $\Delta E_{\mathrm{CAS}} = -91.60\,\mathrm{m}E_{\mathrm{h}}$ per two-atom unit cell, or $-274.79\,\mathrm{m}E_{\mathrm{h}}$ per supercell relative to $\Gamma$-point \texttt{RHF}. The resulting correlated natural occupations $\{1.9526,\, 1.0001,\, 1.0001,\, 0.9999,\, 0.9999,\, 0.0474\}$ give $\operatorname{Tr}[\tilde{\Delta}_2] = 0.6975$ per two-atom cell, confirming fourfold half-filled $K/K'$ Dirac non-idempotency without artificial spin-symmetry breaking.

\subsection{Diamond and Silicon}
\begin{figure}[htbp]
    \centering
    \includegraphics[width=\textwidth]{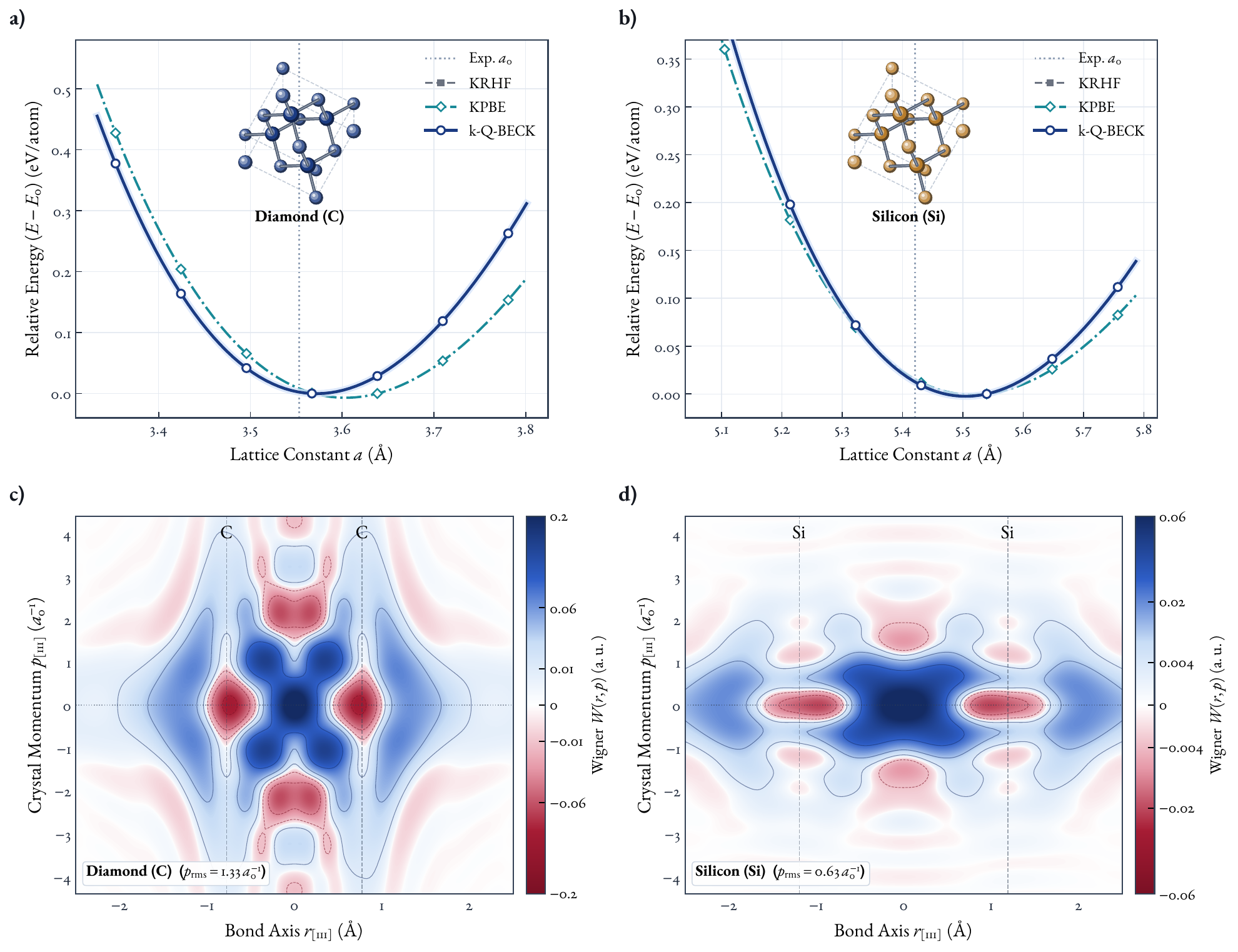}
    \caption{Diamond and silicon covalent crystals in \texttt{gth-tzvp}/\texttt{gth-pade}. a) Diamond and b) silicon third-order Birch--Murnaghan equations of state on a $4\times4\times4$ mesh against zero-point-corrected experimental lattice constants.\cite{schimka2011improved,harl2010assessing} c) Diamond at $d_{\mathrm{C-C}} = 1.547\,\text{\AA}$ and d) silicon at $d_{\mathrm{Si-Si}} = 2.384\,\text{\AA}$ periodic Bloch-space Wigner quasi-probability distributions $W(r_{[111]}, p_{[111]})$ along the tetrahedral $[111]$ covalent bond on matched phase-space axes using $3\times3\times3$ \texttt{RSGDF}, contrasting Heisenberg momentum-space compression with $p_{\mathrm{rms}} = 1.33$ versus $0.63\,a_0^{-1}$ and $sp^3$ nodal Wigner negativity of $15.1\%$ versus $8.0\%$ in crimson.}
    \label{fig:eos}
\end{figure}

To verify that the autonomous cumulant closure does not degrade well-behaved single-reference covalent solids, Figure~\ref{fig:eos} and Table~\ref{tab:eos} report third-order Birch--Murnaghan equation-of-state fits across 7 volume points spanning $\pm 6\%$ lattice strain for diamond and silicon. Calculations cover both \texttt{gth-dzvp-molopt-sr} and \texttt{gth-tzvp} on $3\times3\times3$ and $4\times4\times4$ Monkhorst--Pack meshes, with cohesive energies referenced to isolated open-shell $^3P$ atoms.

\begin{table}[htbp]
\centering
\caption{Third-Order Birch--Murnaghan Equation-of-State Parameters for 3D Diamond (C) and Silicon (Si) on $4\times4\times4$ Monkhorst--Pack Meshes Using Isolated $^3P$ ($S=1$) Atomic References. On these gapped single-reference covalent solids, \texttt{k-Q-BECK} preserves exact idempotency ($\operatorname{Tr}[\tilde{\Delta}_2] < 10^{-14}$) and matches \texttt{KRHF} without artificial correlation bias.}
\label{tab:eos}
\scriptsize
\begin{tabular}{lllccc}
\toprule
Solid & Basis & Method & $a_0$ (\AA) & $B_0$ (GPa) & $E_{\mathrm{coh}}$ (eV/atom) \\
\midrule
Diamond (C) & DZVP-SR & KRHF & 3.4589 & 675.8 & 6.26 \\
Diamond (C) & DZVP-SR & KPBE & 3.4741 & 599.9 & 8.35 \\
Diamond (C) & DZVP-SR & k-Q-BECK & 3.4589 & 675.8 & 6.26 \\
Diamond (C) & TZVP & KRHF & 3.5720 & 546.3 & 5.26 \\
Diamond (C) & TZVP & KPBE & 3.6035 & 455.7 & 7.42 \\
Diamond (C) & TZVP & k-Q-BECK & 3.5720 & 546.3 & 5.26 \\
Diamond (C) & Exp. (ZPE) & Ref. & 3.5530 & 454.7 & 7.55 \\
\midrule
Silicon (Si) & DZVP-SR & KRHF & 5.1950 & 172.2 & 2.46 \\
Silicon (Si) & DZVP-SR & KPBE & 5.1942 & 149.0 & 3.80 \\
Silicon (Si) & DZVP-SR & k-Q-BECK & 5.1950 & 172.2 & 2.46 \\
Silicon (Si) & TZVP & KRHF & 5.5047 & 105.3 & 2.94 \\
Silicon (Si) & TZVP & KPBE & 5.5168 & 85.6 & 4.29 \\
Silicon (Si) & TZVP & k-Q-BECK & 5.5047 & 105.3 & 2.94 \\
Silicon (Si) & Exp. (ZPE) & Ref. & 5.4210 & 100.8 & 4.68 \\
\bottomrule
\end{tabular}
\end{table}

On both wide-gap covalent crystals, \texttt{k-Q-BECK} preserves the single-reference Hartree--Fock limit to machine precision with $\operatorname{Tr}_{\mathrm{BZ}}[\tilde{\Delta}_2] < 10^{-14}$. Across the full $\pm 6\%$ strain range in Table~\ref{tab:eos}, it matches \texttt{KRHF} and \texttt{k-QBE-SCF} within $10^{-13}$ to $10^{-11}\,E_{\mathrm{h}}$, which is ten orders of magnitude below the active cumulant energy in correlated metals and Dirac semimetals. Thus, the closure introduces no spurious correlation in gapped single-reference solids. In \texttt{gth-tzvp} on a $4\times4\times4$ mesh, \texttt{k-Q-BECK} reproduces the underlying Hartree--Fock structural parameters in Figure~\ref{fig:eos}a--b and Table~\ref{tab:eos}. For diamond, we obtain $a_0 = 3.5720\,\text{\AA}$ against the zero-point-corrected experimental value of $3.553\,\text{\AA}$, $B_0 = 546.3\,\mathrm{GPa}$, and $E_{\mathrm{coh}} = 5.26\,\mathrm{eV/atom}$. For silicon, we obtain $a_0 = 5.5047\,\text{\AA}$ against $5.421\,\text{\AA}$ experimentally, $B_0 = 105.3\,\mathrm{GPa}$ against $100.8\,\mathrm{GPa}$, and $E_{\mathrm{coh}} = 2.94\,\mathrm{eV/atom}$. The expected underestimate of cohesive energies relative to experimental values of $7.55$ and $4.68\,\mathrm{eV/atom}$\cite{schimka2011improved,harl2010assessing} reflects the absence of dynamical electron correlation in the present static closure.

Evaluating the periodic Bloch-space Wigner quasi-probability distribution $W(r_{[111]}, p_{[111]})$ along the tetrahedral $[111]$ $\sigma$-bond axis on matched phase-space axes in Figure~\ref{fig:eos}c--d directly visualizes the $5.2\times$ stiffness contrast between diamond and silicon. Spatial confinement along the shorter $1.547\,\text{\AA}$ $\mathrm{C}$--$\mathrm{C}$ bond expands the bond-midpoint crystal-momentum spread by $2.11\times$ relative to the more diffuse $2.384\,\text{\AA}$ $\mathrm{Si}$--$\mathrm{Si}$ bond, raising $p_{\mathrm{rms}}$ from $0.63$ to $1.33\,a_0^{-1}$. It also nearly doubles the quantum Wigner-negative volume from $8.0\%$ to $15.1\%$ at the $sp^3$ atomic cores and finite-momentum nodal lobes.

\subsection{Antiferromagnetic Rock-Salt NiO}

\begin{figure}[!tbp]
    \centering
    \includegraphics[width=\textwidth]{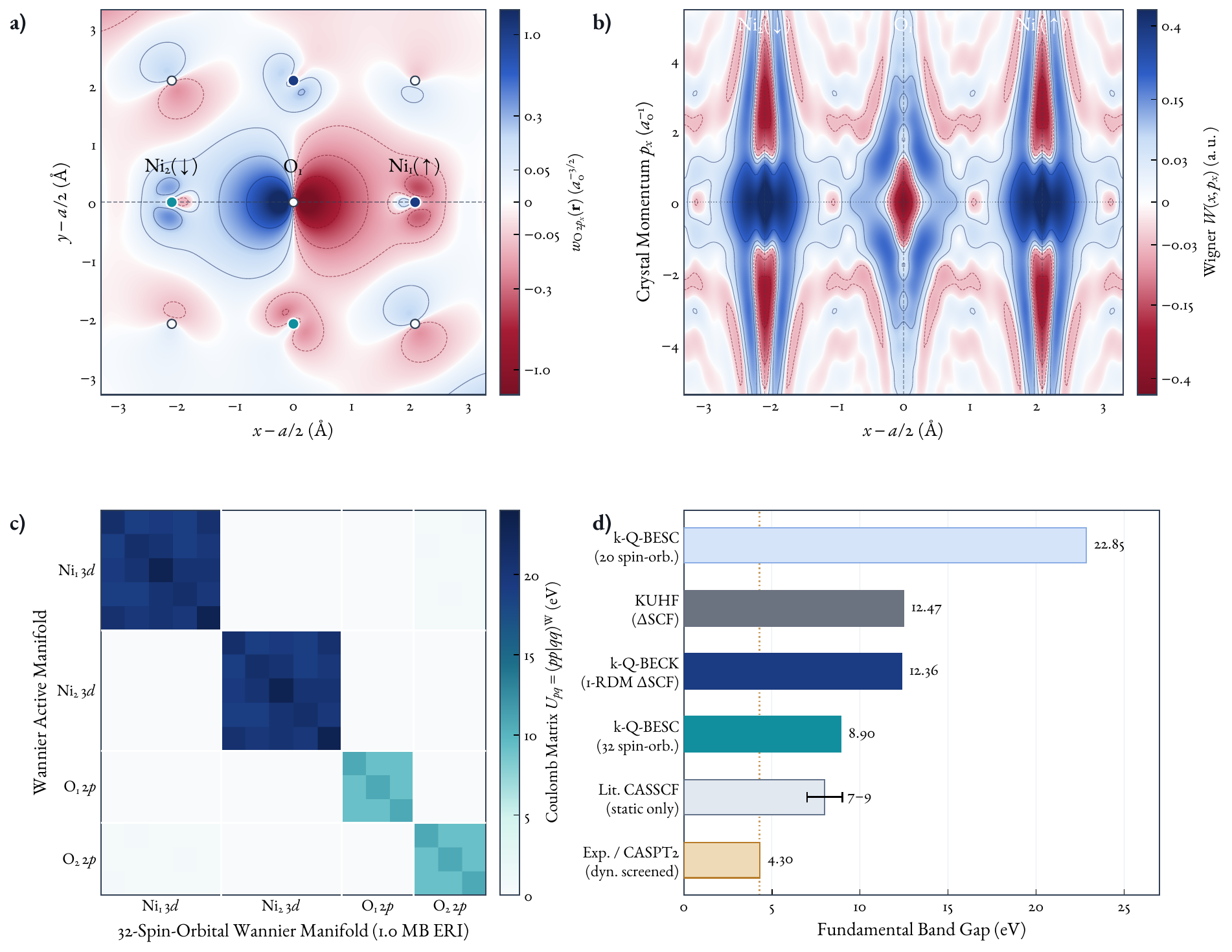}
    \caption{Wannier downfolding, phase-space Wigner negativity, and gap collapse in AFM-II $\mathrm{NiO}$ using $2\times2\times2$ \texttt{RSGDF}, compressing $282.4\,\mathrm{GB}$ to a $1.0\,\mathrm{MB}$ 32-spin-orbital Hamiltonian at $1.36\,\mathrm{GB}$ RSS. a) Real-space $\mathrm{O}_1\,2p_x$ Wannier orbital at $z=a/2$ resolving the $180^\circ$ $\mathrm{Ni}_2(\downarrow)$--$\mathrm{O}_1$--$\mathrm{Ni}_1(\uparrow)$ bridge with $\max |t_{pd}| = 2.14\,\mathrm{eV}$ and $70.3\%$ sparsity below $0.1\,\mathrm{eV}$; dashed line marks the $[100]$ slice. b) \texttt{k-Q-BESC}(28e,16o) Wigner distribution $W(x, p_x)$ along the $[100]$ bridge showing $19.9\%$ Wigner-negative volume in crimson. c) Streamed $16\times16$ Wannier Coulomb matrix $U_{pq}$ with $U_{3d} = 21.85\,\mathrm{eV}$ and $U_{2p} = 10.70\,\mathrm{eV}$. d) Fundamental gap hierarchy showing the $-13.95\,\mathrm{eV}$ static charge-transfer collapse from $22.85$ to $8.90\,\mathrm{eV}$ versus \texttt{CASPT2} and experiment.\cite{sawatzky1984magnitude,domingo2012ab}}
    \label{fig:nio_wannier}
\end{figure}

\begin{figure}[htbp]
    \centering
    \includegraphics[width=\textwidth]{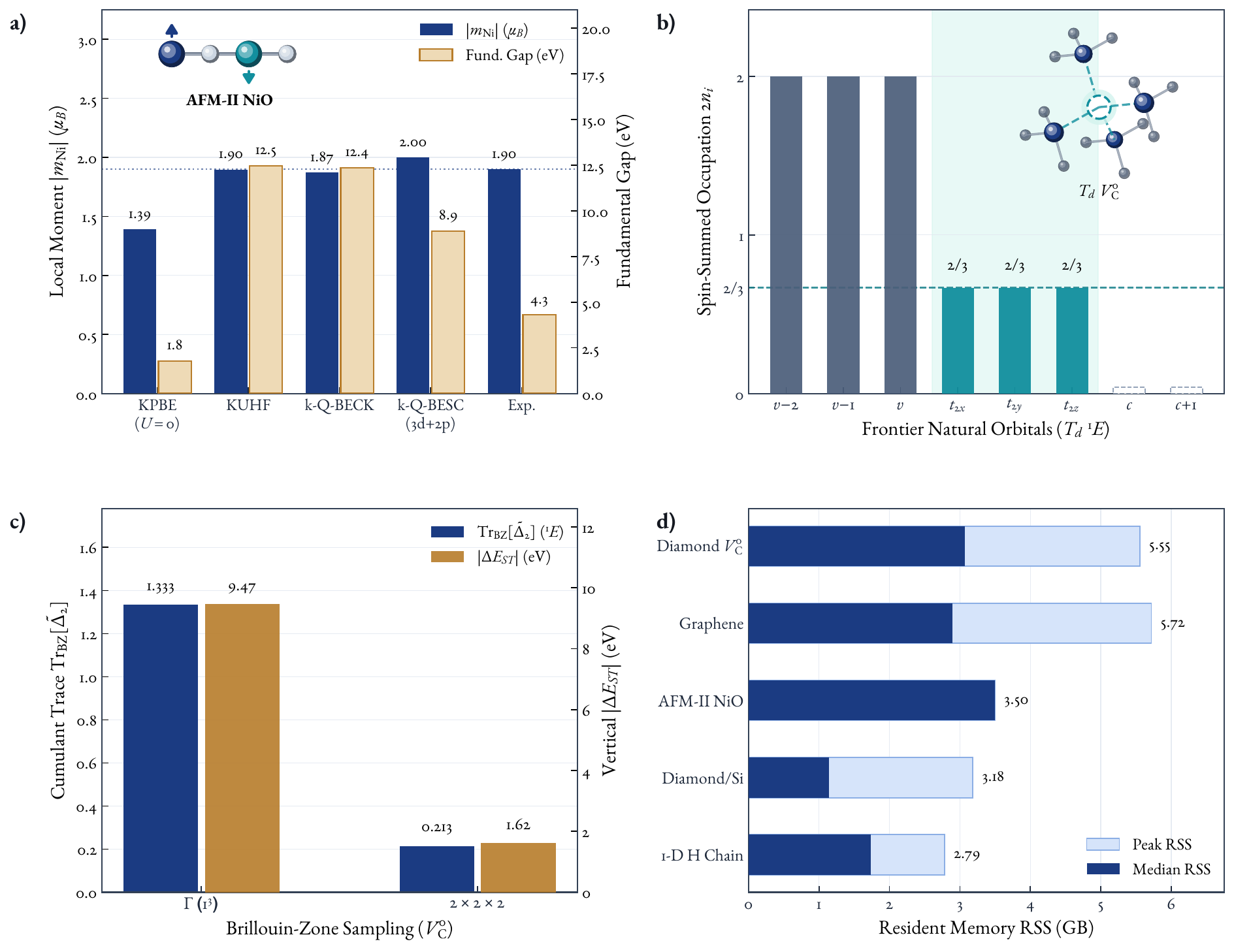}
    \caption{Strongly correlated 3D benchmarks and memory footprint. a) AFM-II $\mathrm{NiO}$ $|m_{\mathrm{Ni}}|$ and fundamental gap across \texttt{KPBE} at $U=0$, \texttt{KUHF}, \texttt{k-Q-BECK}, \texttt{k-Q-BESC}(28e,16o), and experiment.\cite{sawatzky1984magnitude,cheetham1983magnetic} b) Unrelaxed $T_d$ diamond $V_{\mathrm{C}}^0$ frontier natural occupations for $^1E$ at $\Gamma$. c) $V_{\mathrm{C}}^0$ $\operatorname{Tr}_{\mathrm{BZ}}[\tilde{\Delta}_2]$ for $^1E$ and vertical $|\Delta E_{ST}|$ from $\Gamma$ to $2\times2\times2$. d) Median and peak RSS across all five suites under streamed \texttt{RSGDF}.}
    \label{fig:correlated}
\end{figure}

Antiferromagnetic AFM-II rock-salt $\mathrm{NiO}$ in a 4-atom rhombohedral cell at $a = 4.17\,\text{\AA}$ with $2\times2\times2$ \texttt{RSGDF} and 78 AOs tests local spin-symmetry preservation and the progression from mean-field theory to active-space static correlation, summarized in Figure~\ref{fig:correlated}a and Table~\ref{tab:correlated}a. Local Ni $3d$ magnetic moments are computed by Mulliken spin-population analysis. Without empirical Hubbard $+U$ parameters, semilocal \texttt{KPBE} at $U=0$ underestimates the local moment at $1.39\,\mu_B$ and yields a narrow $1.78\,\mathrm{eV}$ $d$--$d$ orbital gap. By contrast, \texttt{KUHF} recovers the local Ni moment of $1.90\,\mu_B$, matching neutron diffraction.\cite{cheetham1983magnetic} Evaluating \texttt{KUHF} with \texttt{exxdiv=None} isolates an exact $+5.47\,\mathrm{eV}$ finite-size Madelung eigenvalue shift under $2\times2\times2$ \texttt{exxdiv="ewald"}, reducing the \texttt{KUHF} indirect orbital gap from $17.98$ to $12.51\,\mathrm{eV}$ and matching the Makov--Payne corrected $\Delta\mathrm{SCF}$ fundamental gap of $12.47\,\mathrm{eV}$. Without material-specific $+U$ parameters, \texttt{k-Q-BECK} converges in 65 cycles at $3.50\,\mathrm{GB}$ peak RSS, maintains $|m_{\mathrm{Ni}}| = 1.87\,\mu_B$, and activates a modest cumulant trace $\operatorname{Tr}_{\mathrm{BZ}}[\tilde{\Delta}_2] = 0.0226$. This produces a Madelung-corrected effective orbital gap of $11.52\,\mathrm{eV}$, or $16.99\,\mathrm{eV}$ with \texttt{ewald}, and a $\Delta\mathrm{SCF}$ fundamental gap of $12.36\,\mathrm{eV}$ with $\Delta E_{\mathrm{cum}} = -0.11\,\mathrm{eV}$.

To capture explicit static correlation beyond the 1-RDM closure without empirical parameters, we stream momentum-conserving 3-index \texttt{RSGDF} integrals directly into Wannier-gauge active spaces within \texttt{k-Q-BESC} at $1.36\,\mathrm{GB}$ peak RSS, shown in Figure~\ref{fig:nio_wannier}. Restricting correlation to the Ni $3d$ shell alone in \texttt{CAS}(16e,10o) gives $\Delta E_{\mathrm{CAS}} = -11.98\,\mathrm{m}E_{\mathrm{h}}$ and a bare Mott--Hubbard $d$--$d$ fundamental gap of $22.85\,\mathrm{eV}$, reflecting the unscreened on-site $U_{3d} = 19.69\,\mathrm{eV}$. Expanding to the full Ni $3d$ + O $2p$ charge-transfer manifold in \texttt{CAS}(28e,16o), illustrated in Figure~\ref{fig:nio_wannier}a--c, increases active-space correlation 45-fold to $\Delta E_{\mathrm{CAS}} = -544.82\,\mathrm{m}E_{\mathrm{h}}$. This collapses the fundamental gap by $-13.95\,\mathrm{eV}$ down to $8.90\,\mathrm{eV}$ while preserving high-spin AFM-II Ni $d^8$ moments of $2.00\,\mu_B$.

In real space in Figure~\ref{fig:nio_wannier}a, the localized $\mathrm{O}_1\,2p_x$ Wannier orbital bridges the $180^\circ$ $\mathrm{Ni}_2(\downarrow)$--$\mathrm{O}_1$--$\mathrm{Ni}_1(\uparrow)$ superexchange triad. Evaluating the exact Bloch--Wannier Wigner distribution $W_{\mathrm{k\text{-}Q\text{-}BESC}}(x, p_x)$ along this $[100]$ superexchange axis in Figure~\ref{fig:nio_wannier}b exposes the phase-space structure of charge-transfer correlation. Exactly $19.9\%$ of the active-manifold phase-space volume is strictly Wigner-negative, concentrated at the odd-parity $\mathrm{O}_1\,2p_x$ nodal core at $x = a/2$ and $p_x = 0$, in symmetric finite-momentum $\mathrm{Ni}\,3d$ interference pockets around $|p_x| \approx 2$ to $4\,a_0^{-1}$, and along the covalent $\mathrm{Ni}$--$\mathrm{O}$ bridging fringes. Our zero-parameter static-correlation gap of $8.90\,\mathrm{eV}$ in Figure~\ref{fig:nio_wannier}d aligns closely with prior ab-initio embedded-cluster \texttt{CASSCF} benchmarks of $7$ to $9\,\mathrm{eV}$,\cite{domingo2012ab} whereas periodic \texttt{UHF} yields $12.5$ to $14.2\,\mathrm{eV}$.\cite{towler1994ab} Closing the remaining gap to the experimental charge-transfer value of $4.30\,\mathrm{eV}$\cite{sawatzky1984magnitude,kunev2007nio} requires out-of-active-space dynamical correlation and dielectric screening with $\varepsilon_\infty \approx 5.4$, as captured by embedded \texttt{CASPT2}+DRF at $4.0$ to $4.3\,\mathrm{eV}$\cite{domingo2012ab} or exchange-screened \texttt{RDMFT} power functionals at $4.1$ to $4.9\,\mathrm{eV}$.\cite{sharma2008reduced,sharma2013spectral}

\begin{table}[htbp]
\centering
\caption{Strongly Correlated Three-Dimensional Solid-State Benchmarks: (a) Antiferromagnetic (AFM-II) Rock-Salt $\mathrm{NiO}$ ($2\times2\times2$ RSGDF, 78 AOs); (b) Unrelaxed $T_d$ 16-Atom $2\times2\times2$ Diamond Neutral Vacancy $V_{\mathrm{C}}^0$ ($a_1^2 t_2^2$ Open-Shell Manifold, 195--208 AOs).}
\label{tab:correlated}
\scriptsize
\setlength{\tabcolsep}{3.6pt}

\textbf{(a) Antiferromagnetic Rock-Salt $\mathrm{NiO}$ ($2\times2\times2$ RSGDF)}
\vspace{2pt}

\begin{tabular}{lcccccc}
\toprule
Method & $E_{\mathrm{tot}}$ ($E_{\mathrm{h}}$) & Orb.\ Gap\textsuperscript{a} (eV) & Fund.\ Gap\textsuperscript{b} (eV) & $|m_{\mathrm{Ni}}|$ ($\mu_B$) & $\operatorname{Tr}[\tilde{\Delta}_2]$ & RSS (MB) \\
\midrule
KPBE ($U=0$) & -371.225672 & 1.78 & 0.40 & 1.39 & --- & 3498.5 \\
KUHF & -367.681665 & 12.51 (17.98) & 12.47 & 1.90 & --- & 3498.5 \\
\texttt{k-Q-BECK} (65 cyc) & -367.682100 & 11.52 (16.99) & 12.36 & 1.87 & 0.0226 & 3498.5 \\
\texttt{k-Q-BESC} Ni $3d$ (16e,10o) & -367.693644 & --- & 22.85 & 2.00 & 0.0001 & 1355.2 \\
\texttt{k-Q-BESC} Ni $3d$+O $2p$ (28e,16o) & -368.226490 & --- & 8.90 & 2.00 & 0.0022 & 1355.2 \\
\midrule
Lit.\ Periodic UHF\cite{towler1994ab} & --- & 12.5--14.2 & --- & 1.90 & --- & --- \\
Lit.\ Emb.\ CASSCF (static)\cite{domingo2012ab} & --- & --- & 7--9 & $\sim$2.0 & --- & --- \\
Lit.\ Emb.\ CASPT2+DRF (dyn.)\cite{domingo2012ab} & --- & --- & 4.0--4.3 & $\sim$1.9 & --- & --- \\
Lit.\ RDMFT Power Func.\cite{sharma2008reduced,sharma2013spectral} & --- & --- & 4.1--4.9 & $\sim$1.9 & --- & --- \\
Exp.\ Ref.\cite{sawatzky1984magnitude,cheetham1983magnetic} & --- & --- & 4.30 & 1.90 & --- & --- \\
\bottomrule
\end{tabular}

\vspace{7pt}
\textbf{(b) Unrelaxed $T_d$ 16-Atom Diamond Neutral Vacancy $V_{\mathrm{C}}^0$ ($a_1^2 t_2^2$)}
\vspace{2pt}

\begin{tabular}{llccccc}
\toprule
System / Mesh & Method / State & $E_{\mathrm{tot}}$ ($E_{\mathrm{h}}$) & $\Delta E$ (eV) & $\langle S^2 \rangle$ & $\operatorname{Tr}[\tilde{\Delta}_2]$ & RSS (MB) \\
\midrule
Pristine ($2^3$) & \texttt{k-Q-BECK} (16 C) & -88.627946 & --- & 0.000 & 0.0000 & 5448.7 \\
$V_{\mathrm{C}}^0$ ($\Gamma$) & \texttt{k-Q-BECK} $^1E$ (15 C) & -82.144412 & --- & 0.000 & 1.3333 & 1295.0 \\
$V_{\mathrm{C}}^0$ ($2^3$) & \texttt{k-Q-BECK} $^1E$ (15 C) & -82.656479 & 0.000 (ref.) & 0.000 & 0.2129 & 5553.9 \\
$V_{\mathrm{C}}^0$ ($2^3$) & \texttt{k-Q-BECK} $^3T_1$ (15 C) & -82.715933 & $-1.618$ & 2.618 & 0.0000 & 4602.4 \\
\midrule
$V_{\mathrm{C}}^0$ ($\Gamma$)\textsuperscript{c} & \texttt{k-Q-BESC}(2,3) $^3T_1$ (3-fold) & -72.229538 & 0.000 (ref.) & 2.000 & 1.0000 & 4216.3 \\
$V_{\mathrm{C}}^0$ ($\Gamma$)\textsuperscript{c} & \texttt{k-Q-BESC}(2,3) $^1E$ (2-fold) & -72.223771 & $+0.157$ & 0.000 & 1.0000 & 4216.3 \\
$V_{\mathrm{C}}^0$ ($\Gamma$)\textsuperscript{c} & \texttt{k-Q-BESC}(2,3) $^1T_2$ / $^1A_1$ & --- & $+3.426$ / $+5.296$ & 0.000 & --- & 4216.3 \\
\bottomrule
\end{tabular}

\vspace{2pt}
\par\noindent\scriptsize\textsuperscript{a}Madelung-corrected ($N_k\to\infty$ / \texttt{exxdiv=None}) indirect orbital gap; parenthetical values include the finite-size $2\times2\times2$ \texttt{exxdiv="ewald"} Madelung shift ($+5.47\,\mathrm{eV}$). \textsuperscript{b}Fundamental gap $E(N+1)+E(N-1)-2E(N)$: Makov--Payne corrected $\Delta\mathrm{SCF}$ for \texttt{KUHF}/\texttt{k-Q-BECK} (raw for \texttt{KPBE}) and neutral-bath Wannier active-space FCI IP+EA for \texttt{k-Q-BESC}. \textsuperscript{c}\texttt{k-Q-BESC}(2,3) evaluated on the $T_d$-symmetric $t_2^2$ active manifold (\texttt{exxdiv=None}).
\end{table}

\subsection{Neutral Carbon Vacancy \texorpdfstring{$V_{\mathrm{C}}^0$}{VC0} in Diamond}
The unrelaxed $T_d$ neutral carbon vacancy $V_{\mathrm{C}}^0$ in a 16-atom $2\times2\times2$ diamond supercell with 15 C atoms and 195 AOs hosts a triply degenerate $t_2^2$ open-shell defect manifold whose many-body spectrum comprises $^1E$, $^1T_2$, $^1A_1$, and $^3T_1$ states.\cite{davies1974gr1,gali2008ab,ma2020quantum} On this unrelaxed $T_d$ geometry, un-smeared \texttt{KPBE} at $T_{\mathrm{smear}} = 0\,\mathrm{K}$ fails to converge for the spin-restricted $t_2^2$ manifold at both $\Gamma$ and $2\times2\times2$. Initialized from a symmetric atomic guess, spin-restricted \texttt{k-Q-BECK} converges smoothly to a $T_d$-symmetric closed-shell ensemble with uncorrelated 1-RDM spin estimator $\langle S^2 \rangle_{\mathrm{1-RDM}} = 0.000$. It recovers the exact symmetric fractional occupation $n_i = 1/3$ per spin across the three degenerate $t_2$ orbitals, giving $\operatorname{Tr}[\tilde{\Delta}_2] = 1.3333 = 4/3$ at $\Gamma$ in 37 cycles at $1.30\,\mathrm{GB}$ RSS, and $\operatorname{Tr}_{\mathrm{BZ}}[\tilde{\Delta}_2] = 0.2129$ across the dispersive $2\times2\times2$ defect band in 25 cycles at $5.55\,\mathrm{GB}$ RSS in Figure~\ref{fig:correlated}b--c.

Because identical one-particle fractional occupations $n_i = 1/3$ can arise from distinct two-particle density matrices, the 1-RDM closure establishes a symmetric spin-restricted ensemble rather than separating individual $^1E$, $^1T_2$, and $^1A_1$ irreducible representations. Passing the $T_d$-symmetric \texttt{k-Q-BECK} frontier manifold directly into active-band \texttt{k-Q-BESC}(2,3) using \texttt{CASCI}(2e,3o) on the triply degenerate $t_2^2$ orbitals with \texttt{exxdiv=None} at $4.22\,\mathrm{GB}$ peak RSS resolves the exact many-body $T_d$ multiplet ladder cleanly in Table~\ref{tab:correlated}b. We obtain a threefold-degenerate $^3T_1$ ground triplet with $\langle S^2 \rangle = 2.000$, a twofold-degenerate $^1E$ first excited singlet at $+0.157\,\mathrm{eV}$ with $\langle S^2 \rangle = 0.000$ and embedded $\operatorname{Tr}[\tilde{\Delta}_2] = 1.0000$, a threefold-degenerate $^1T_2$ singlet at $+3.426\,\mathrm{eV}$, and a non-degenerate $^1A_1$ singlet at $+5.296\,\mathrm{eV}$. Thus, \texttt{k-Q-BECK} supplies symmetry-preserving $T_d$ crystal orbitals for exact downstream multiplet embedding via \texttt{k-Q-BESC}. For the high-spin $^3T_1$ triplet seeded from a spin-aligned \texttt{KUHF} determinant, \texttt{k-Q-BECK} converges to $-82.715933\,E_{\mathrm{h}}$ with Brillouin-zone-averaged $\langle S^2 \rangle_{\mathrm{BZ}} = 2.618$ at $4.60\,\mathrm{GB}$ RSS. This yields a vertical unrelaxed $T_d$ singlet--triplet splitting of $\Delta E_{ST} = -1.618\,\mathrm{eV}$ on the $2\times2\times2$ mesh, reduced from $-9.470\,\mathrm{eV}$ at $\Gamma$ by finite-size defect-band dispersion in the 16-atom supercell; fully converged defect multiplet splittings require larger supercells.

Across all 125 archived periodic calculations in this study, our seven-channel energy accounting covering intra-band kinetic, electron--ion core, Hartree, exchange, BGK collision, cumulant correlation, and Ewald nuclear repulsion satisfies exact arithmetic additivity to within $1.78\times 10^{-14}\,E_{\mathrm{h}}$. The maximum global electron trace error is $8.67\times 10^{-13}$, and peak resident memory remains strictly below $5.72\,\mathrm{GB}$ in Figure~\ref{fig:correlated}d.

\section{Conclusions}
We have formulated and validated the periodic Bloch-space Quantum Boltzmann Equation, \texttt{k-QBE-SCF}, its autonomous cumulant-kernel closure, \texttt{k-Q-BECK}, and active-band two-body cumulant embedding, \texttt{k-Q-BESC}, for crystalline solids. By uniting thresholded Bloch L\"owdin orthonormalization, $N$-representable damped BGK relaxation with global Brillouin-zone chemical-potential equilibration, $\mathbf{G}=\mathbf{0}$ trace-neutral susceptibility screening, and a commensurate supercell-invariant non-idempotency potential, the framework operates without material-specific empirical parameters. Across five solid-state suites, it smoothly tracks hydrogen-chain Mott dissociation while diagnosing real-space localization via $S_{\mathrm{config}}(\mathbf{k})$, eliminates zero-temperature Dirac-cone instabilities in graphene without thermal energy distortion, preserves the single-reference Hartree--Fock limit in gapped covalent crystals, maintains local magnetism in AFM-II $\mathrm{NiO}$, and stabilizes symmetric degenerate defect manifolds in the diamond neutral vacancy $V_{\mathrm{C}}^0$ within a compact memory footprint below $5.72\,\mathrm{GB}$.

Where quantitative multi-bond static entanglement, explicit many-body multiplet resolution, or charge-transfer correlation are needed, the stationary 1-RDM closure provides a clean, non-divergent foundation for downstream \texttt{k-Q-BESC} embedding and arithmetically additive seven-channel energy partitioning, \texttt{Q-KEDA}. This hierarchy is demonstrated by exact $\mathrm{H}_{10}$ \texttt{CASSCF}(10,10) stretch and Peierls parity, the $-13.95\,\mathrm{eV}$ charge-transfer gap collapse in streamed 32-spin-orbital Ni $3d$ + O $2p$ $\mathrm{NiO}$, and the $T_d$ $V_{\mathrm{C}}^0$ singlet--triplet multiplet ladder. Out-of-active-space dynamical correlation and dielectric screening, such as second-order perturbative \texttt{PT2} extensions atop \texttt{k-Q-BESC}, remain clearly delineated for future work. Because \texttt{k-Q-BESC} requires only active-space 1-RDM and 2-RDM cumulant feedback over compact, sparse, real-valued Wannier Hamiltonians streamed out-of-core from \texttt{RSGDF}, it also serves directly as a symmetry-preserving classical host for fault-tolerant quantum-computing oracles, including quantum phase estimation and shadow-tomography 2-RDM estimators, on larger strongly correlated oxide and point-defect manifolds beyond classical FCI.

\section*{Data Availability Statement}
All benchmark datasets, seven-channel energy partitions, SHA-256 integrity manifests, and standalone \texttt{PySCF}\cite{sun2017gaussian,sun2020recent} verification scripts supporting the findings of this study are publicly archived on Zenodo (\url{https://doi.org/10.5281/zenodo.24746910}, release \texttt{v1.0.3}) and mirrored on GitHub (\url{https://github.com/point-reyes-sound/kqbe-solid-state-data}). Interactive, zero-installation verification of \texttt{k-Q-BECK} and \texttt{k-Q-BESC} calculations on the reported periodic benchmarks is additionally accessible through the Point Reyes Sound compute interface at \url{https://api.pointreyessound.com/docs}. Aspects of the underlying \texttt{k-QBE-SCF}, \texttt{k-Q-BECK}, and \texttt{k-Q-BESC} periodic solver architectures are the subject of pending patent applications (Indian Convention Patent Application No.~202634144024\cite{chakraborty2026kqbe_patent} and U.S.\ Provisional Patent Application No.~64/033,274); accordingly, internal solver implementations are not distributed publicly.

\section*{Competing Interests}
R.C.\ is the Founder and Chief Executive Officer of Point Reyes Sound, Inc., which holds commercial rights to the disclosed phase-space transport software stack, and is the true and first inventor on the patent filings disclosed herein. Point Reyes Sound, Inc.\ has filed Indian Convention Patent Application No.~202634144024 on December~1, 2026 at The Patent Office, Kolkata (Docket~42195, CBR~17596), titled \textit{``Bloch-Space Quantum Boltzmann Solver with Autonomous $\mathcal{O}(N_k N_{\mathrm{AO}}^3)$ Cumulant-Kernel Closure, Out-of-Core Integral Streaming, and Automated Semiconductor TCAD Trap-Table Generation''}\cite{chakraborty2026kqbe_patent} and claiming convention priority to U.S.\ Provisional Patent Application No.~64/033,274 (filed April~8, 2026), covering the \texttt{k-QBE-SCF}, \texttt{k-Q-BECK}, and \texttt{k-Q-BESC} frameworks. Related aspects of the discrete molecular cumulant-kernel methodology and seven-channel Kinetic Energy Decomposition Analysis (\texttt{Q-KEDA}) are covered by co-pending Indian Convention Patent Application No.~202634135090 (filed November~11, 2026, Docket~39655, CBR~16416) and Indian Convention Patent Application No.~202634144016 (filed December~1, 2026, Docket~42190, CBR~17594). The author declares no other competing financial interests.

\begin{suppinfo}
Supporting Information includes supercell-to-$\mathbf{k}$-mesh and molecular vacuum parity verification tables (Section S1), full 125-point seven-channel energy additivity audit metrics (Section S2), unrelaxed $T_d$ diamond $V_{\mathrm{C}}^0$ convergence and \texttt{k-Q-BESC}(2,3) multiplet diagnostics (Section S3), the controlled seven-method graphene ablation and per-iteration $N$-representability audit (Section S4), and the AFM-II $\mathrm{NiO}$ band-gap observable, $\Delta\mathrm{SCF}$, and streamed \texttt{k-Q-BESC} memory audit (Section S5).
\end{suppinfo}

\bibliography{references}

\clearpage
\section*{Supporting Information}
\setcounter{equation}{0}
\renewcommand{\theequation}{S\arabic{equation}}

\section*{S1. Consistency Verification: Supercell and Molecular Vacuum Limits}
Table~S1 summarizes the mathematical consistency invariants verified prior to production solid-state benchmarks.

\begin{table}[htbp]
\centering
\caption*{Table S1: Supercell-to-$\mathbf{k}$-Mesh Parity, Molecular Vacuum Parity, and Global Charge Conservation.}
\scriptsize
\setlength{\tabcolsep}{3.5pt}
\begin{tabular}{llcc}
\toprule
Verification Invariant & Test System & Measured Value & Tolerance \\
\midrule
Supercell vs.\ $\mathbf{k}$-mesh (\texttt{k-QBE-SCF}) & $\mathrm{H}_2$ ($1\times1\times4$) vs.\ $\mathrm{H}_8$ ($\Gamma$) & $3.62e-10\,E_{\mathrm{h}}$ & $< 1.0\times 10^{-8}\,E_{\mathrm{h}}$ \\
Supercell vs.\ $\mathbf{k}$-mesh (\texttt{k-Q-BECK}) & $\mathrm{H}_2$ ($1\times1\times4$) vs.\ $\mathrm{H}_8$ ($\Gamma$) & $5.76e-10\,E_{\mathrm{h}}$ & $< 1.0\times 10^{-8}\,E_{\mathrm{h}}$ \\
Molecular Vacuum Parity ($\mathrm{H}_2$) & $20\,\text{\AA}$ cubic box ($\Gamma$) vs.\ molecular \texttt{Q-BECK} & $7.77e-07\,E_{\mathrm{h}}$ & $< 1.0\times 10^{-6}\,E_{\mathrm{h}}$ \\
Molecular Vacuum Parity ($\mathrm{H}_4$) & $20\,\text{\AA}$ cubic box ($\Gamma$) vs.\ molecular \texttt{Q-BECK} & $7.89e-07\,E_{\mathrm{h}}$ & $< 1.0\times 10^{-6}\,E_{\mathrm{h}}$ \\
Global Electron Conservation & All consistency meshes & $3.11e-14$ & $< 1.0\times 10^{-12}$ \\
\bottomrule
\end{tabular}
\end{table}

\section*{S2. Seven-Channel Periodic Energy Partition Additivity}
Every archived periodic benchmark point exports a seven-channel energy decomposition compatible with downstream Kinetic Energy Decomposition Analysis (\texttt{Q-KEDA}):
\begin{equation}
    E_{\mathrm{tot}} = E_{\mathrm{kin}} + E_{\mathrm{ext}} + E_{\mathrm{Hartree}} + E_{\mathrm{exchange}} + E_{\mathrm{BGK,coll}} + E_{\mathrm{cumulant}} + E_{\mathrm{Ewald,nuc}}.
\end{equation}
Across all 125 audited benchmark payloads in the public archive, the maximum additivity residual is $1.78e-14\,E_{\mathrm{h}}$ (tolerance $< 1.0\times 10^{-12}\,E_{\mathrm{h}}$) and the maximum global electron trace error is $8.67e-13$ (tolerance $< 1.0\times 10^{-12}$), with zero leftover transient HDF5 integral files and peak resident memory $5717.9\,\mathrm{MB}$.

\section*{S3. Unrelaxed $T_d$ Diamond Neutral Vacancy Diagnostics \& \texttt{k-Q-BESC}(2,3) Multiplets}
On the exact unrelaxed $T_d$ 16-atom $2\times2\times2$ diamond neutral vacancy supercell ($V_{\mathrm{C}}^0$, 15 C atoms, 195 AOs), un-smeared $T_{\mathrm{smear}} = 0\,\mathrm{K}$ \texttt{KPBE} fails to converge for the triply degenerate $t_2^2$ manifold at both $\Gamma$ and $2\times2\times2$, whereas spin-restricted \texttt{k-Q-BECK} initialized from a symmetric atomic guess converges cleanly to a $T_d$-symmetric closed-shell ensemble ($\langle S^2 \rangle_{\mathrm{1-RDM}} = 0.000$) with $\operatorname{Tr}[\tilde{\Delta}_2] = 1.3333$ at $\Gamma$ and $\operatorname{Tr}_{\mathrm{BZ}}[\tilde{\Delta}_2] = 0.2129$ at $2\times2\times2$. Using a spin-aligned \texttt{KUHF} initialization and Brillouin-zone-averaged spin-squared evaluation, the $^3T_1$ triplet converges to $-82.715933\,E_{\mathrm{h}}$ ($\langle S^2 \rangle_{\mathrm{BZ}} = 2.618$) with vertical singlet--triplet splitting $\Delta E_{ST} = -1.618\,\mathrm{eV}$ on the $2\times2\times2$ mesh. Passing the $T_d$-symmetric \texttt{k-Q-BECK} $t_2^2$ manifold into active-band \texttt{k-Q-BESC}(2,3) (\texttt{exxdiv=None}) resolves the exact many-body $T_d$ multiplet spectrum: threefold $^3T_1$ ($-72.229538\,E_{\mathrm{h}}$, $\langle S^2 \rangle = 2.000$, $\operatorname{Tr}[\tilde{\Delta}_2] = 1.0000$), twofold $^1E$ ($+0.157\,\mathrm{eV}$, $\langle S^2 \rangle = 0.000$, $\operatorname{Tr}[\tilde{\Delta}_2] = 1.0000$), threefold $^1T_2$ ($+3.426\,\mathrm{eV}$), and non-degenerate $^1A_1$ ($+5.296\,\mathrm{eV}$).

\section*{S4. Controlled Graphene Ablation and Per-Iteration $N$-Representability Audit}
To distinguish autonomous Bloch-BGK cumulant regularization from both standard SCF stabilization and conventional Fermi--Dirac thermal smearing, Table~S2 reports a seven-method controlled ablation on $12\times12\times1$ symmetry-reduced graphene ($\omega_{\mathrm{eff}} = 0.0451\,E_{\mathrm{h}}$). Even damped and level-shifted $T=0$ \texttt{KPBE} fails to converge, whereas \texttt{k-QBE-SCF} converges to $1.05\times 10^{-7}$ with exact idempotency. Matched-width Fermi--Dirac smearing ($\sigma = \omega_{\mathrm{eff}} = 0.0451\,E_{\mathrm{h}}$) corrupts the total energy upward by $+36.5\,\mathrm{m}E_{\mathrm{h}}$, whereas \texttt{k-Q-BECK} avoids thermal energy distortion and exhibits a $+7.0\%$ non-idempotency enhancement from self-consistent Fock dressing ($\operatorname{Tr}_{\mathrm{BZ}}[\tilde{\Delta}_2] = 0.3891$ vs.\ $0.3637$ undressed). Across all iterations of \texttt{k-Q-BECK}, the orthonormal 1-RDM spectrum remains strictly within $[-2.91\times 10^{-16},\, 1.000000]$ with maximum per-iteration trace error $8.88\times 10^{-15}$, verifying ensemble 1-RDM $N$-representability throughout convergence.

\begin{table}[htbp]
\centering
\caption*{Table S2: Controlled Ablation on $12\times12\times1$ Symmetry-Reduced Graphene (\texttt{gth-dzvp-molopt-sr}/\texttt{gth-pade}).}
\footnotesize
\setlength{\tabcolsep}{4.5pt}
\begin{tabular}{lccccc}
\toprule
Method & Conv. & Cycles & $E_{\mathrm{tot}}$ ($E_{\mathrm{h}}$) & $\operatorname{Tr}_{\mathrm{BZ}}[\tilde{\Delta}_2]$ & Final Residual \\
\midrule
\texttt{KPBE} ($T=0$, default) & No & 45 & $-11.427529$ & $0.0000$ & $1.04\times 10^{-2}$ \\
\texttt{KPBE} ($T=0$, damp 0.55 + shift 0.20) & No & 13 & $-11.427706$ & $0.0000$ & $2.52\times 10^{-4}$ \\
\texttt{KPBE} (FD smear, $\sigma = 0.005\,E_{\mathrm{h}}$) & Yes & 5 & $-11.427561$ & $0.0173$ & $7.81\times 10^{-6}$ \\
\texttt{KPBE} (FD smear, matched $\sigma = 0.0451\,E_{\mathrm{h}}$) & Yes & 7 & $-11.391102$ & $0.3637$ & $2.53\times 10^{-8}$ \\
\texttt{k-QBE-SCF} ($T=0$, BGK + CDIIS) & Yes & 36 & $-11.427619$ & $0.0000$ & $1.05\times 10^{-7}$ \\
\texttt{k-Q-BECK} ($c_{\mathrm{dress}} = 0$, undressed) & Yes & 22 & $-11.432773$ & $0.3637$ & $1.25\times 10^{-7}$ \\
\texttt{k-Q-BECK} (full) & Yes & 21 & $-11.433133$ & $0.3891$ & $2.31\times 10^{-7}$ \\
\bottomrule
\end{tabular}
\end{table}

\section*{S5. AFM-II NiO Band-Gap Diagnostic, $\Delta\mathrm{SCF}$, and Streamed \texttt{k-Q-BESC} Memory Audit}
Table~S3 summarizes the observable-definition and band-edge audit on 4-atom AFM-II $\mathrm{NiO}$ ($2\times2\times2$ \texttt{RSGDF}, $N_{\mathrm{AO}}=78$, $N_{\mathrm{aux}}=276$). Under $2\times2\times2$ \texttt{exxdiv="ewald"}, occupied eigenvalues experience an exact finite-size Madelung shift of $-\xi_{\mathrm{Mad}}(2\times2\times2) = -0.200898\,E_{\mathrm{h}} = -5.467\,\mathrm{eV}$ while virtual eigenvalues remain unshifted (\texttt{KUHF(ewald)} $17.978\,\mathrm{eV}$ vs.\ \texttt{KUHF(None)} $12.511\,\mathrm{eV}$). Independent $\Delta\mathrm{SCF}$ calculations ($E(N+1)+E(N-1)-2E(N)$ with Makov--Payne image correction $+\xi_{\mathrm{Mad}}(\text{cell},\Gamma) = +10.933\,\mathrm{eV}$) confirm unscreened fundamental gaps of $12.47\,\mathrm{eV}$ (\texttt{KUHF}) and $12.36\,\mathrm{eV}$ (\texttt{k-Q-BECK}, $\Delta E_{\mathrm{cum}} = -0.109\,\mathrm{eV}$). Streaming momentum-conserving 3-index \texttt{RSGDF} integrals in batches ($\texttt{blksize}=128$, $11.88\,\mathrm{MB}$/batch; avoiding the $282.4\,\mathrm{GB}$ full AO 4-index tensor) into Wannier-gauge active spaces within \texttt{k-Q-BESC} lowers peak RSS to $1.36\,\mathrm{GB}$ ($2.80\,\mathrm{GB}$ across charged states) and collapses the fundamental gap from $22.85\,\mathrm{eV}$ (Ni $3d$ \texttt{CAS}(16e,10o)) to $8.90\,\mathrm{eV}$ (Ni $3d$ + O $2p$ \texttt{CAS}(28e,16o)).

\begin{table}[htbp]
\centering
\caption*{Table S3: AFM-II $\mathrm{NiO}$ ($2\times2\times2$ \texttt{RSGDF}) Band-Edge Character, Madelung-Corrected Gaps, and \texttt{k-Q-BESC} Diagnostics.}
\scriptsize
\setlength{\tabcolsep}{2.5pt}
\begin{tabular}{lccccc}
\toprule
Method & Indir./Dir.\ (eV) & Mad.-Free (eV) & Fund.\ (eV) & VBM & CBM \\
\midrule
\texttt{KPBE} ($U=0$) & $1.78$/$1.78$ & $1.78$ & $0.40$ & $93\%\,\mathrm{Ni}\,3d,\,6\%\,\mathrm{O}\,2p$ & $75\%\,\mathrm{Ni}\,3d,\,24\%\,\mathrm{O}\,2p$ \\
\texttt{KUHF} (\texttt{ewald}) & $17.98$/$18.48$ & $12.51$ & $12.47$ & $88\%\,\mathrm{O}\,2p,\,11\%\,\mathrm{Ni}\,3d$ & $44\%\,\mathrm{Ni}\,4s,\,0\%\,\mathrm{Ni}\,3d$ \\
\texttt{k-Q-BECK} ($F_{\mathrm{eff}}$) & $16.99$/$17.70$ & $11.52$ ($12.42$)\textsuperscript{a} & $12.36$ & $80\%\,\mathrm{O}\,2p,\,19\%\,\mathrm{Ni}\,3d$ & $44\%\,\mathrm{Ni}\,4s,\,0\%\,\mathrm{Ni}\,3d$ \\
\texttt{k-Q-BESC} Ni $3d$ & --- & --- & $22.85$ & Ni $3d$ ($U_{3d}=19.7\,\mathrm{eV}$) & Ni $3d$ \\
\texttt{k-Q-BESC} $3d$+$2p$ & --- & --- & $8.90$ & O $2p$/Ni $3d$ CT & Ni $3d\,e_g$ \\
\bottomrule
\end{tabular}
\vspace{2pt}
\par\noindent\scriptsize\textsuperscript{a}Parenthetical value ($12.42\,\mathrm{eV}$) is the Madelung-free bare-Fock gap at the converged \texttt{k-Q-BECK} density.
\end{table}

\end{document}